%% file: main.tex
\documentclass[aps,prb,amsmath,amssymb,reprint,longbibliography,superscriptaddress,floatfix]{revtex4-2}

\DeclareMathOperator*{\argmin}{\arg\!\min}

\usepackage[T1]{fontenc}
\usepackage[utf8]{inputenc}
\usepackage{graphicx}
\usepackage{amsfonts}
\usepackage{mathtools}
\usepackage{nicefrac}
\usepackage{physics}
\usepackage{textgreek}
\usepackage{placeins}

\usepackage{xcolor}
\usepackage{url}
\usepackage[caption=false]{subfig}
\usepackage[hidelinks]{hyperref}
\usepackage{longtable}
\usepackage{array}
\usepackage{multirow}
\usepackage{dcolumn}
\usepackage{float}
\usepackage{listings}
\usepackage{upquote}
\newcolumntype{d}[1]{D{.}{.}{#1}}

\input{commands}

\begin{document}
\title{Kohn-Sham Inversion within the Projector-Augmented-Wave Method}

\author{Pooria Dabbaghi}
\email{pooria@hi.is}
\affiliation{Science Institute and Faculty of Physical Sciences, University of Iceland, 107 Reykjav\'ik, Iceland}
\affiliation{Department of Energy Conversion and Storage, Technical University of Denmark, Agnes Nielsens Vej 301, 2800 Kongens Lyngby, Denmark}
\author{Yorick Schmerwitz}
\affiliation{Max-Planck-Institut f\"ur Kohlenforschung, 45470 M\"ulheim an der Ruhr, Germany}
\author{Ville Korpelin}
\affiliation{Science Institute and Faculty of Physical Sciences, University of Iceland, 107 Reykjav\'ik, Iceland}
\author{Hannes Jónsson}
\affiliation{Science Institute and Faculty of Physical Sciences, University of Iceland, 107 Reykjav\'ik, Iceland}
\author{Philipp Hansmann}
\affiliation{Department of Physics, Friedrich-Alexander-Universit\"at Erlangen/N\"urnberg, 91058 Erlangen, Germany}
\affiliation{Science Institute and Faculty of Physical Sciences, University of Iceland, 107 Reykjav\'ik, Iceland}
\author{Juan Maria Garcia Lastra}
\affiliation{Department of Energy Conversion and Storage, Technical University of Denmark, Agnes Nielsens Vej 301, 2800 Kongens Lyngby, Denmark}
\author{Piotr de Silva}
\email{pdes@dtu.dk}
\affiliation{Department of Energy Conversion and Storage, Technical University of Denmark, Agnes Nielsens Vej 301, 2800 Kongens Lyngby, Denmark}
\author{Elvar~\"Orn~J\'onsson}
\email{elvarorn@hi.is}
\affiliation{Science Institute and Faculty of Physical Sciences, University of Iceland, 107 Reykjav\'ik, Iceland}

\date{December 1, 2026}

\begin{abstract}
We present an inverse Kohn-Sham method within the projector-augmented-wave (PAW) framework, implemented in the GPAW code.
Starting from a target density, the method determines a local exchange-correlation potential through a reformulation of partial-differential-equation-constrained optimization (PDE-CO) that consistently treats the smooth and atom-centered PAW contributions.
The plane-wave representation enables systematically controlled inversions under periodic boundary conditions while retaining applicability to finite, spin-paired, and spin-polarized systems. 
We assess the method for bulk LiF, Si, MgO, Cu, and Fe, and for the molecules C$_3$H$_8$ and O$_2$, using target densities from semilocal, hybrid, Hartree-Fock, and correlated wave function calculations.
The results demonstrate accurate density recovery and yield the corresponding all-electron local potentials and eigenvalues, while highlighting the regularization required for stable inversion in the framework of PAW.
\end{abstract}

\maketitle
\input{intro}
\input{theory}
\input{imp}
\input{computational_details}
\input{results}

\input{summary}

\begin{acknowledgments}
We thank Jens J{\o}rgen Mortensen for fruitful discussions and guidance on GPAW. This work was supported by the Icelandic Research Fund, grant agreements no.\ 2410644 and 2611846. Computer resources, data storage, and IT user support were provided by the Icelandic Research e-Infrastructure (IREI), funded by the Icelandic Infrastructure Fund, and the pre-exascale supercomputer LUMI through the AI Factory Antenna Iceland (AIFA-ICE) Horizon Europe project grant no. 101263254.
\end{acknowledgments}

\section*{Code and Data Availability}
The implementation is publicly available via a merge request in the GPAW repository~\cite{iksimp}.
The supporting data and scripts for running the inversions and generating the figures are available on Zenodo~\cite{iks_zenodo}.
\FloatBarrier
\input{appendix}
\vspace{2em}
\FloatBarrier
\bibliography{references}
\clearpage
\onecolumngrid
\input{si}
\end{document}

%% file: commands.tex
\DeclarePairedDelimiter{\altket}{\vert}{\rangle}
\DeclarePairedDelimiter{\altbra}{\langle}{\vert}
\newcommand{\altbraket}[2]{\ensuremath{\braket{\smash{#1}}{\smash{#2}}}}

\newcommand{\functional}[2]{#1{\left[#2\right]}}
\newcommand{\function}[2]{#1{(#2)}}
\newcommand{\funcr}[1]{\function{#1}{\vrr}}
\newcommand{\vrr}{\mathbf{r}}
\newcommand{\rd}{\mathrm{d}}

\newcommand{\funcd}[2]{\frac{\partial{#1}}{\partial{#2}}}

\newcommand{\functionald}[2]{\frac{\delta{#1}}{\delta{#2}}}



%% file: intro.tex
\section{Introduction}

Kohn-Sham (KS) density functional theory (DFT) \cite{ks1965} is, in principle, exact for calculating ground-state densities and energies,
if the exact exchange-correlation (xc) functional $\functional{E_{xc}}{n}$ were known.
In practice, one starts from a density functional approximation (DFA) to construct the local KS effective potential,
\begin{equation}
	\label{eq:kseff}
	\funcr{\functional{v_{s}}{n}} = \funcr{\functional{v_{\mathrm{ext}}}{n}} + \funcr{\functional{v_{H}}{n}} + \funcr{\functional{v_{xc}}{n}},
\end{equation}
and solves the one-body KS equations until self-consistency is reached.
The external potential $v_\mathrm{ext}$ and the Hartree potential $v_H$ are known, whereas the approximation enters through the xc potential
$v_{xc} = \delta{E_{xc}}/{\delta n}$.
Kohn-Sham inversion (iKS), also known as density-to-potential inversion, supports the development of more accurate DFAs by finding the local xc potential whose self-consistent KS density $n$ best matches a target density $n_\mathrm{t}$:
\begin{equation}
	\label{eq:iksproblem}
	\argmin_{v_{xc}}
	\left\|
	n_\mathrm{t} - n
	\right\|_{\mathcal{L}}
\end{equation}
where $\mathcal{L}$ represents a norm.
Under suitable $v$-representability conditions \cite{levy1979universal,lieb1983dft}, this minimization determines an xc potential consistent with the target density; the potential is unique up to an additive constant by the Hohenberg-Kohn (HK) theorem \cite{hk1964}.
Inverting accurate ground-state densities yields corresponding xc potentials and provides a direct means of assessing approximate ones.

Beyond the development of DFAs, density inversion is central to quantum embedding,
the partitioning of densities into smooth one-electron fragments \cite{sah}, and subsystem DFT \cite{subsystemdft,mordovina2019embedding}.
iKS is also closely related to optimized effective potential (OEP) theory \cite{oep1,oep2,WuYang},
which seeks a local potential associated with a nonlocal or orbital-dependent operator.
The eigenvalues of the resulting local potential, and their differences from their generalized KS (gKS) counterparts \cite{gks},
are of considerable theoretical and practical interest \cite{baerends2016,lfxbandgaps}.
iKS methods also provide a natural interface to machine learning, both by generating density-potential training pairs \cite{tozer1996exchange,nagai2018neural,zhou2019cnn3d,iksml2024,yang2023mltdxc,kzgml,mlhk}
and by offering an alternative to learning just xc energies \cite{cider2024,ryabov2020neural}.

iKS algorithms include iterative update schemes based on direct summation over the KS equations \cite{lb},
methods based on the Hartree potential of the density difference \cite{zmp,callow2020screening,hollins2016local,lucia2023},
and methods based on the static KS density-density response function \cite{gorling1992,schipper1997basis,kollmar2014response,zhang2018matrix,gorling2022,gorling-openshell,gould-lieb-response}.
These schemes can be understood as practical realizations of the minimization of the Levy-Lieb functional \cite{Kumar_2019}.
Constrained-optimization methods include the Wu--Yang density-inversion method~\cite{wuyang2003inversion} and partial-differential-equation-constrained optimization (PDE-CO)~\cite{jensen-inverse-dft,shi-wasserman-iks,pdeco,kzg-openshell}.
The PDE-CO approach
minimizes the density difference $\|n_\mathrm{t} - n\|^2$ subject to the KS equations and orthonormality of KS orbitals.

Wave-function-based constructions provide a complementary route to local potentials~\cite{schipper1998rdm,rks,mrks,kananenka2013direct,khanna2025averaging}.
In a finite basis, these potentials need not reproduce the input density exactly and can differ from those obtained by direct density inversion~\cite{kumar2020densityamplitude}, but they can provide useful initial guesses for PDE-CO~\cite{kzg-rks}.
Inversion also gives access to kinetic and correlation energies and tests of exact functional constraints~\cite{fauser2025ratios}.

Methods differ substantially in their trade-offs between accuracy, robustness, computational cost, and the scope of applicability.
Practical inversions use finite representations of density and potential and are subject to numerical noise.
A density that is invertible on a finite grid need not yield a regular potential in the continuum limit~\cite{wagner2014exact}.
Small perturbations of $n_\mathrm{t}$ can lead to disproportionately large changes in the recovered potential,
so that the inversion behaves effectively as an ill-posed problem \cite{shi-wasserman-iks,rethink2025}.
This instability is amplified by the smoothing character of the kinetic-energy operator in the KS equations.
Finite representations may consequently admit multiple potentials that fit the target density equally well,
and unconstrained optimizations can produce unphysical oscillations, particularly with highly flexible potential representations or overly aggressive minimization.

An important goal for iKS is to make density inversions routine \cite{gould-lieb-response,invdft2025}.
Much of the development of iKS has concerned atoms and small molecules, using both atom-centered orbital bases and real-space representations.
These approaches have different finite-basis and boundary-condition limitations.
Recent work has increasingly addressed
open-shell systems \cite{baerends2004openshell,rks,mrks,gorling-openshell,gould-lieb-response,kzg-openshell},
as well as periodic systems within pseudopotential frameworks \cite{lucia2023,hollins2016local,lfxbandgaps,matguarantee,bohle2026regularized}.
Several dedicated iKS packages are now available \cite{n2v2022,kspie2021,invdft2025}, although coupling them to their underlying DFT codes can be cumbersome.
Recent efforts have instead incorporated inversion capabilities directly into widely used plane-wave codes
\cite{lfxbandgaps,castep,schmitz2025algorithmic,matguarantee,dftk}.
Here, we formulate an iKS algorithm within the projector-augmented-wave (PAW) method \cite{blochl1994,blochl2003} and implement it in the open-source real-space grid based PAW code GPAW \cite{GPAW1,GPAW2,GPAW2024}.

The PAW method replaces the rapidly oscillating all-electron (AE) wave functions near the nuclei with smooth pseudo (PS) wave functions related through a linear transformation.
Within the frozen-core approximation, PAW can approach the accuracy of an AE calculation at substantially lower computational cost. Combined with a plane-wave basis or a real-space grid, it treats periodic boundary conditions efficiently and provides access to AE quantities. These systematically convergent representations provide a controlled setting for DFT calculations and, by extension, for density inversion.

PDE-CO methods have achieved high inversion accuracy with systematically convergent finite-element bases for closed- and open-shell molecules \cite{pdeco,kzg-openshell,invdft2025,gavini2026}.
We reformulate PDE-CO for PAW by separating the smooth and atom-centered density contributions and optimizing their associated potential components consistently.
This construction supports spin-paired and spin-polarized periodic systems, including magnetic bulk inversions, which have been demonstrated in only a few previous studies~\cite{hollins2016local,lfxbandgaps,ravindran2026qmc}.
The separate treatment of smooth and atom-centered contributions also suggests a possible extension to the linearized augmented-plane-wave (LAPW) method, where the potential has distinct muffin-tin and interstitial representations~\cite{betzinger2011}.
We demonstrate the implementation for bulk solids and molecules using target densities from semilocal, hybrid, Hartree-Fock, and correlated wave function calculations.
The resulting densities, local potentials, and eigenvalues are used to assess accuracy and the regularization required for stable inversions.

The remainder of this work is organized as follows.
Section~\ref{sec:theory} develops the iKS formulation within PAW and our PDE-CO approach.
Section~\ref{sec:imp} describes the implementation and the regularizations required. Sec.~\ref{sec:comp} gives the computational details.
Section~\ref{sec:results} presents results for selected bulk solids and molecules, and Sec.~\ref{sec:conclusion} concludes the paper.

%% file: theory.tex
\section{Theory}
\label{sec:theory}
We use Bl\"ochl's PAW formulation~\cite{blochl1994,blochl2003}, assuming frozen cores and non-overlapping augmentation spheres.
For collinear spin, we write $\alpha=(n,\mathbf{k},\sigma)$ for band $n$, wave vector $\mathbf{k}$, and spin $\sigma$.
The AE orbitals $\psi_\alpha=\hat{T}\tilde{\psi}_\alpha$ correspond to smooth PS orbitals satisfying
$\hat{\tilde{H}}_\sigma\tilde{\psi}_\alpha=\varepsilon_\alpha\hat{S}\tilde{\psi}_\alpha$,
where $\hat{\tilde{H}}_\sigma=\hat{T}^{\dagger}\hat{H}_\sigma\hat{T}$ and $\hat{S}=\hat{T}^{\dagger}\hat{T}$.
The transformation and Hamiltonian decomposition are given in Appendix~\ref{app:paw}.

The resulting AE spin density separates into PS and one-center contributions,
\begin{equation}
	\funcr{n_\sigma}=\funcr{\tilde{n}_\sigma}
	+\sum_a\left[\funcr{n^a_\sigma}-\funcr{\tilde{n}^a_\sigma}\right].
	\label{eq:paw_ae_density}
\end{equation}
The smooth PS density is $\funcr{\tilde{n}_\sigma}=\sum_{\alpha\in\sigma}f_\alpha\abs{\funcr{\tilde{\psi}_\alpha}}^2+\frac{1}{2}\sum_a\funcr{\tilde{n}_c^a}$.
The spin-resolved occupations $f_\alpha=\function{f}{\varepsilon_\alpha,\mu}\in[0,1]$ are given by a differentiable smearing function with fixed width and chemical potential $\mu$.
Throughout, $\sum_{\mathbf{k}}$ includes the normalized k-point weights, $\sum_\alpha=\sum_\sigma\sum_{\mathbf{k}}\sum_n^{\mathrm{occ}}$, and $\sum_{\alpha\in\sigma}$ fixes the spin channel.
Spin-paired quantities follow by summing the two channels.
The one-center density matrices and corrections are
\begin{equation}
	\begin{aligned}
		D^a_{\sigma i_1i_2} & =\sum_{\alpha\in\sigma}f_\alpha
		\altbraket{\tilde{\psi}_\alpha}{\tilde{p}^a_{i_1}}
		\altbraket{\tilde{p}^a_{i_2}}{\tilde{\psi}_\alpha},                              \\
		\funcr{n^a_\sigma}-\funcr{\tilde{n}^a_\sigma}
		                    & =\sum_{i_1i_2}D^a_{\sigma i_1i_2}\funcr{\Delta^a_{i_1i_2}}
		+\frac{1}{2}\left[\funcr{n_c^a}-\funcr{\tilde{n}_c^a}\right],
	\end{aligned}
	\label{eq:paw1}
\end{equation}
where $a$ labels atoms, $i$ combines the angular-momentum indices $(l,m)$ with a reference-energy index, and $\Delta^a_{i_1i_2}$ is the AE-PS partial-wave product difference defined in Appendix~\ref{app:paw}.
Here, $\phi_i^a$, $\tilde{\phi}_i^a$, and $\tilde{p}_i^a$ are the AE real partial waves, PS real partial waves, and projectors; $n_c^a$ and $\tilde{n}_c^a$ are the AE and PS frozen-core densities.

The corresponding xc contribution to the Hamiltonian consists of the smooth local term $\tilde{v}_{xc,\sigma}$ and the one-center correction
\begin{equation}
	\Delta H^{a,\mathrm{xc}}_{\sigma i_1i_2}
	=\altbra{\phi^a_{i_1}}v^a_{xc,\sigma}\altket{\phi^a_{i_2}}
	-\altbra{\tilde{\phi}^a_{i_1}}\tilde{v}^a_{xc,\sigma}\altket{\tilde{\phi}^a_{i_2}}.
\end{equation}
For a density-based DFA, $\tilde{v}_{xc,\sigma}$, $v^a_{xc,\sigma}$, and $\tilde{v}^a_{xc,\sigma}$ are obtained as
$\functional{v_{xc,\sigma}}{\tilde{n}_\uparrow,\tilde{n}_\downarrow}$,
$\functional{v_{xc,\sigma}}{n^a_\uparrow,n^a_\downarrow}$, and
$\functional{v_{xc,\sigma}}{\tilde{n}^a_\uparrow,\tilde{n}^a_\downarrow}$, respectively.
In iKS, they are unknown local potential components to be determined.
The corresponding AE potential is reconstructed as
\begin{equation}
	\funcr{v_{xc,\sigma}}=\funcr{\tilde{v}_{xc,\sigma}}
	+\sum_a\left[\funcr{v^a_{xc,\sigma}}-\funcr{\tilde{v}^a_{xc,\sigma}}\right],
	\label{eq:paw_ae_xc_potential}
\end{equation}
with the one-center corrections confined to their augmentation spheres.
The HK correspondence fixes the AE KS effective potential from the AE density, up to an additive constant, and hence the AE xc potential when the electrostatic terms are fixed.
The PAW partition resolves rapid spatial variations near nuclei; uniqueness concerns the reconstructed AE potential, not its individual components.
For computational convenience, we optimize these components separately, using strong regularization to constrain the partition and maintain physically reasonable component potentials (see Sec.~\ref{sec:imp}).

The inversion requires the target PS densities $\tilde{n}_{\text{t},\sigma}$ and one-center matrices $D^a_{\text{t},\sigma}$.
These are available directly from PAW calculations or reconstructed from a correlated one-particle density matrix in a compatible PAW basis (Appendix~\ref{app:reconstruct}); a total AE density alone does not specify them.
We compare these components in their native representations to avoid resolving the sharp one-center features on the global grid.
The objective is $J = \sum_\sigma(\tilde{J}_\sigma + \sum_a J^a_\sigma)$, where
\begin{equation}
	\begin{aligned}
		\tilde{J}_\sigma & = \int \funcr{w_\sigma}
		\funcr{\delta\tilde{n}^2_{\sigma}}\,\rd\vrr, \\
		J^a_\sigma       & = \int \funcr{w^a_\sigma}
		\left[ \sum_{i_1i_2} \delta{D^{a}_{\sigma i_1i_2}}
		\funcr{\Delta^a_{i_1i_2}}\right]^2\,\rd\vrr,
	\end{aligned}
	\label{eq:objective}
\end{equation}
with the PS density difference
$\delta\funcr{\tilde{n}_\sigma}=\funcr{\tilde{n}_{\text{t},\sigma}}-\funcr{\tilde{n}_\sigma}$
and the element-wise difference of one-center density matrices
$\delta{D^a_{\sigma i_1i_2}}= D^a_{\text{t},\sigma i_1i_2} - D^a_{\sigma i_1i_2}$.
We assume identical PAW setups and frozen-core densities for the target and inversion, so the core terms cancel.
The nonnegative weights $w_\sigma$ and $w^a_\sigma$ control the relative emphasis on different spatial regions.

Following the PDE-CO approach of Kanungo et al.~\cite{pdeco,kzg-openshell,invdft2025,gavini2026}, we impose the transformed KS equations, orbital normalization, and electron-number constraint through the Lagrangian
\begin{widetext}
	\begin{equation}
		\label{eq:lagrangian}
		\begin{aligned}
			\mathcal{L}_0 = J
			 & + \sum_\alpha
			\int \funcr{p^*_\alpha}
			(\hat{\tilde{H}}_\sigma - \varepsilon_\alpha\hat{S})
			\funcr{\tilde{\psi}_\alpha}\,\rd\vrr + \mathrm{c.c.} \\
			 & + \sum_\alpha u_\alpha
			\left(\int \funcr{\tilde{\psi}^*_\alpha}\hat{S}\funcr{\tilde{\psi}_\alpha}\,\rd\vrr - 1\right)
			+ \eta\left(\sum_\alpha f_\alpha - N_e\right).
		\end{aligned}
	\end{equation}
\end{widetext}
The adjoint functions $p_\alpha$, real normalization multipliers $u_\alpha$, and real scalar $\eta$ enforce the KS equations, orbital normalization, and valence electron number $N_e$, respectively.

To obtain the adjoint equations, we first define the one-center coupling coefficients
\begin{equation}
	\delta\Phi^a_{\sigma i_1i_2} = \sum_{i_3i_4}
	\delta{D^a_{\sigma i_3i_4}}
	\int \funcr{w^a_\sigma}\funcr{\Delta^a_{i_3i_4}}
	\funcr{\Delta^a_{i_1i_2}}\,\rd\vrr,
\end{equation}
which provides the atomic PAW-corrections to the Hermitian difference operator
\begin{equation}
	\label{eq:vdiff}
	\hat{V}^{\text{diff}}_\sigma = 2\funcr{w_\sigma}\delta\funcr{\tilde{n}_\sigma}
	+ 2\sum_a\sum_{i_1i_2}
	\altket{\tilde{p}_{i_1}^a}\delta\Phi^a_{\sigma i_1i_2}\altbra{\tilde{p}_{i_2}^a}.
\end{equation}
The resulting equations for the adjoint variables are
\begin{align}
	(\hat{\tilde{H}}_\sigma - \varepsilon_\alpha\hat{S})\funcr{p_\alpha}
	         & = f_\alpha\hat{V}^{\text{diff}}_\sigma\funcr{\tilde{\psi}_\alpha}
	- u_\alpha\hat{S}\funcr{\tilde{\psi}_\alpha},
	\label{eq:adjoint_eq}                                                                 \\
	u_\alpha & = f_\alpha
	\altbra{\tilde{\psi}_\alpha}\hat{V}^{\text{diff}}_\sigma\altket{\tilde{\psi}_\alpha}, \\
	\altbra{p_\alpha}\hat{S}\altket{\tilde{\psi}_\alpha} + \mathrm{c.c.}
	         & = \funcd{f_\alpha}{\varepsilon_\alpha}
	\left(\eta - \altbra{\tilde{\psi}_\alpha}\hat{V}^{\text{diff}}_\sigma\altket{\tilde{\psi}_\alpha}\right),
	\label{eq:adjoint_gauge}                                                              \\
	\eta\sum_\alpha\funcd{f_\alpha}{\mu}
	         & = \sum_\alpha\funcd{f_\alpha}{\mu}
	\altbra{\tilde{\psi}_\alpha}\hat{V}^{\text{diff}}_\sigma\altket{\tilde{\psi}_\alpha}.
	\label{eq:chemical_multiplier}
\end{align}
Stationarity of $\mathcal{L}_0$ with respect to $\tilde{\psi}^*_\alpha$ gives the adjoint equation [Eq.~\eqref{eq:adjoint_eq}], and projecting it onto $\altbra{\tilde{\psi}_\alpha}$ fixes the normalization multiplier $u_\alpha$.
Stationarity with respect to $\varepsilon_\alpha$ constrains the component of $p_\alpha$ along $\tilde{\psi}_\alpha$, while stationarity with respect to $\mu$ determines $\eta$.

Once the KS and adjoint equations are solved, the gradient with respect to the PS xc potential is
\begin{equation}
	\label{eq:ps_grad}
	\functionald{\mathcal{L}_0}{\funcr{\tilde{v}_{xc,\sigma}}}
	= \sum_{\alpha\in\sigma}\funcr{p^*_\alpha}\funcr{\tilde{\psi}_\alpha} + \mathrm{c.c.}
\end{equation}
For the atomic gradients, we define the Hermitian one-center adjoint matrices
\begin{equation}
	p^a_{\sigma i_1i_2} = \sum_{\alpha\in\sigma}\Bigl[
	\altbraket{p_\alpha}{\tilde{p}^a_{i_1}}\!
	\altbraket{\tilde{p}^a_{i_2}}{\tilde{\psi}_\alpha}
	+\altbraket{\tilde{\psi}_\alpha}{\tilde{p}^a_{i_1}}\!
	\altbraket{\tilde{p}^a_{i_2}}{p_\alpha}\Bigr].
\end{equation}
The resulting derivatives are
\begin{equation}
	\begin{aligned}
		\functionald{\mathcal{L}_0}{\funcr{v^a_{xc,\sigma}}}
		 & = \sum_{i_1i_2}p^a_{\sigma i_1i_2}\funcr{\phi^{a}_{i_1}}\funcr{\phi^a_{i_2}},                  \\
		\functionald{\mathcal{L}_0}{\funcr{\tilde{v}^a_{xc,\sigma}}}
		 & = -\sum_{i_1i_2}p^a_{\sigma i_1i_2}\funcr{\tilde{\phi}^{a}_{i_1}}\funcr{\tilde{\phi}^a_{i_2}}.
	\end{aligned}
	\label{eq:atomic_grad}
\end{equation}

The difference operator $\hat{V}^{\mathrm{diff}}_\sigma$ supplies the driving term in the adjoint equations.
Its matrix elements determine the coupling between degenerate KS orbitals in the general block formulation~\cite{kzg-openshell,invdft2025}.
For degenerate states, the band formulation above applies when the difference matrix is diagonal within each degenerate subspace in the chosen KS basis.
Appendix~\ref{app:degen} presents the general block equations and discusses the symmetry conditions for this reduction, including in spin-polarized systems.

%% file: imp.tex
\section{Regularization and numerical implementation}
\label{sec:imp}

Independent optimization of the three PAW xc potential components leaves their partition underdetermined (Sec.~\ref{sec:theory}).
For example, adding a potential $\bar v^a$ localized within an augmentation sphere to both $\tilde v_{xc,\sigma}$ and $\tilde v^a_{xc,\sigma}$ leaves the reconstructed AE potential in Eq.~\eqref{eq:paw_ae_xc_potential} unchanged.
The corresponding cancellation in the PAW Hamiltonian is exact for a complete one-center expansion and approximate for a finite partial-wave basis \cite{blochl1994,blochl2003,GPAW2}.
The atomic potentials also enter the Hamiltonian only through their partial-wave matrix elements, leaving further variations unconstrained by the density objective.
To suppress these poorly determined variations, we add penalties on the smooth and one-center potentials to the Lagrangian,
\begin{align}
	\mathcal{L}              & = \mathcal{L}_0+\mathcal{L}_{\mathrm{s}}+\mathcal{L}_{\mathrm{b}}+\mathcal{L}_{\mathrm{c}}+\mathcal{L}_{\mathrm{t}},
	\label{eq:regularization}                                                                                                                       \\
	\mathcal{L}_{\mathrm{s}} & = \lambda_{\mathrm{s}}\sum_\sigma
	\int\abs{\nabla\tilde v_{xc,\sigma}}^2\,\rd\vrr,
	\label{eq:lambdareg}
\end{align}
where $\mathcal{L}_{\mathrm{s}}$, $\mathcal{L}_{\mathrm{b}}$, $\mathcal{L}_{\mathrm{c}}$, and $\mathcal{L}_{\mathrm{t}}$ are the smoothness, boundary, core, and tie penalties, respectively.
The smoothness term penalizes spatial variations in $\tilde v_{xc,\sigma}$.

Independent updates can spoil the matching of the AE and PS atomic potentials where their partial waves coincide.
We penalize this mismatch with a weight that increases outward,
\begin{align}
	\mathcal{L}_{\mathrm{b}} & = \lambda_{\mathrm{b}}\sum_{a\sigma}
	\int w^a_{\mathrm{b}}(r)
	\left(v^a_{xc,\sigma}-\tilde v^a_{xc,\sigma}\right)^2\,\rd\vrr,
	\label{eq:lambdaboundary}                                       \\
	w^a_{\mathrm{b}}(r)      & = \frac{1-\cos[\pi x^a(r)^2]}{2},
	\qquad x^a(r)=\min\left(\frac{2r}{3r_c^a},1\right),
\end{align}
where $r=\abs{\vrr-\mathbf R^a}$ and $r_c^a$ is the largest partial-wave cutoff radius of atom $a$.

Near the nucleus, the atomic response is restricted to partial-wave products, and any fixed core density cancels from the residual.
We stabilize this potential by penalizing deviations from a reference potential,
\begin{align}
	\mathcal{L}_{\mathrm{c}} & = \lambda_{\mathrm{c}}\sum_{a\sigma}
	\int w^a_{\mathrm{c}}(r)
	\left(v^a_{xc,\sigma}-v^{a,\mathrm{ref}}_{xc,\sigma}(r)\right)^2\,\rd\vrr,
	\label{eq:lambdacore}                                                                                                    \\
	w^a_{\mathrm{c}}(r)      & = \sqrt{\frac{n_c^a(r)}{\max_r n_c^a(r)}}\left(1+\frac{r_{\mathrm{ref}}^2}{r^2+r_0^2}\right),
	\label{eq:core_weight}
\end{align}
where $v^{a,\mathrm{ref}}_{xc,\sigma}(r)$ is the LSDA exchange potential evaluated on the spherical average of the target AE one-center spin densities, including the frozen core.
The core weight emphasizes the region near the nucleus, with $r_{\mathrm{ref}}=1$~Bohr and $r_0=0.05$~Bohr.
For setups without a frozen core, we set $w^a_{\mathrm{c}}=1$.

If the one-center PS potential drifts from the smooth potential, the mismatch can introduce a residual nonlocal contribution through the projectors.
We limit this drift through a weighted potential-energy difference,
\begin{align}
	\mathcal{L}_{\mathrm{t}} & = \lambda_{\mathrm{t}}\sum_{a\sigma}\left(\Delta E^a_\sigma\right)^2,
	\label{eq:lambdatie}                                                                             \\
	\Delta E^a_\sigma        & = \int w^a_{\mathrm{t}}(r)\,\tilde n^a_{\mathrm{t},\sigma}(\vrr)
	\left[\tilde v^a_{xc,\sigma}(\vrr)-\tilde v_{xc,\sigma}(\vrr)\right]\rd\vrr,
	\label{eq:tie_mismatch}                                                                          \\
	w^a_{\mathrm{t}}(r)      & = \frac{1+\cos[\pi\min(r/r_c^a,1)]}{2}.
\end{align}
The tie weight vanishes smoothly at $r_c^a$, confining the comparison to $r<r_c^a$.
This penalty constrains the weighted potential-energy difference rather than enforcing pointwise agreement, avoiding a numerically fragile projection of $\tilde v_{xc,\sigma}$ onto the augmentation spheres.
The target PS one-center density $\tilde n^a_{\mathrm{t},\sigma}$ and the additions to the potential gradients are given in Appendix~\ref{app:regularization}.

These regularization terms are not necessary for density minimization and can sometimes hinder optimization by competing with the gradients arising from the density error alone (Table~\ref{tab:si_noreg_density} in the SI).
Conversely, the density-error terms can dominate the regularization terms, leaving large penalty values at the final step (Table~\ref{tab:si_regularization} in the SI).
One could instead impose these conditions as hard constraints on the gradients, but we do not do so to retain flexibility.
Regularization can also produce artifacts where the weights overlap.
We therefore keep the weights localized to their relevant regions, although some overlap effects can remain.
We find that regularization is unnecessary for inverting densities from semilocal calculations, whereas unregularized inversion of densities from nonlocal calculations can produce unphysical potentials (Sec.~\ref{sec:si_noreg} in the SI).

\subsection{Implementation}

The method is implemented in GPAW~\cite{GPAW2024,iksimp} for plane-wave and finite-difference representations of the wave functions.
The smooth xc potential is represented on a uniform rectilinear grid and the one-center potentials on radial grids with Lebedev angular quadrature.
At each objective evaluation, the transformed KS equations are solved for the current xc potentials, allowing the orbitals and occupations to respond.
The electrostatic terms are evaluated from the target smooth density and one-center matrices and remain fixed throughout the inversion.

For isolated atoms, where the present PAW inversion generally performs poorly, we provide a separate AE Gaussian-basis implementation based on orbital expansion (Appendix~\ref{app:orbital_expansion})~\cite{dabbaghi2025thesis}.

The implementation also provides a two-electron integral calculator and a PySCF~\cite{pyscf2020} interface for generating correlated target densities~\cite{iksimp}.

Listing~\ref{lst:iks} gives an example for a SCAN target density.
The regularization, adjoint-solver, and optimizer settings are available as keyword arguments.

\begin{lstlisting}[float=tbp,
xleftmargin=0.02\columnwidth,
xrightmargin=0.02\columnwidth,
backgroundcolor=\color{gray!10},
rulecolor=\color{gray!60},
basicstyle=\ttfamily\normalsize\linespread{1}\selectfont,
caption={Inversion of a SCAN target density from an LDA xc potential,
	retaining the target's PBE PAW setups. 
	The inverted potentials are saved to the checkpoint file.},label={lst:iks}
]
from gpaw import GPAW
from gpaw.iks import iKS
from gpaw.xc.numericalxc import NumericalXC
target = GPAW('scan.gpw')
xc = NumericalXC.from_other_xc(
    'LDA', target.density, setup_name='PBE')
calc = GPAW(mode='pw', xc=xc, txt='iks.txt')
iks = iKS(target.density, calc,
          atoms=target.atoms)
iks.run()
calc.write('iks.gpw')
\end{lstlisting}

\subsection{Adjoint equations}

An expansion over the calculated KS states provides the initial guess for the adjoints (Appendix~\ref{app:orbital_expansion}).
MINRES~\cite{minres} then solves the adjoint equations [Eq.~\eqref{eq:adjoint_eq}] in the full orbital representation, including for complex orbitals, using the corresponding inner product.
States are grouped into blocks according to an eigenvalue tolerance $\delta\varepsilon$, with nearby levels treated as degenerate when the tolerance is nonzero.
The adjoints are projected onto the $\hat S$-orthogonal complements of their respective blocks to obtain $p_{\alpha}^{\perp}$, before adding the in-block contributions arising from the occupation response on the right-hand side of Eq.~\eqref{eq:adjoint_gauge}.
For $\delta\varepsilon=0$, exactly degenerate states remain grouped; separate orbital equations are recovered only for distinct eigenvalues (see Appendix~\ref{app:degen}).

All inversions presented here use a common Fermi level and hence a common $\eta$ for both spin channels.
Other occupation constraints are discussed in Appendix~\ref{app:occupation_constraints}.

\subsection{Optimization}

The potentials are updated using a custom limited-memory Broyden-Fletcher-Goldfarb-Shanno (L-BFGS) optimizer~\cite{liu1989lbfgs} with an Armijo backtracking line search~\cite{armijo1966}.
Its inner product combines the smooth-grid and one-center volume integrals to account for their different quadrature measures.

The accuracy of an inversion is measured by the unweighted $L^1$ density error per valence electron,
$\mathcal{E}_1=\tilde{\mathcal{E}}_1+\sum_a\mathcal{E}^a_1$, where
\begin{equation}
	\begin{aligned}
		\tilde{\mathcal{E}}_1 & =\frac{1}{N_e}\sum_\sigma\int\abs{\delta\tilde n_\sigma(\vrr)}\,\rd\vrr,                                    \\
		\mathcal{E}^a_1       & =\frac{1}{N_e}\sum_\sigma\int\abs{\sum_{i_1i_2}\delta D^a_{\sigma i_1i_2}\Delta^a_{i_1i_2}(\vrr)}\,\rd\vrr,
	\end{aligned}
	\label{eq:l1_error}
\end{equation}
where $N_e$ is the number of valence electrons; $\mathcal{E}_1$ and its components are dimensionless.
The PS and one-center terms are integrated on their respective grids, as in the objective of Eq.~\eqref{eq:objective}.
By the PAW density decomposition [Eq.~\eqref{eq:paw_ae_density}] and the triangle inequality, $\mathcal{E}_1$ is an upper bound to the $L^1$ norm of the AE density error per valence electron.

The optimization stops on convergence, stagnation, or line-search failure.
Convergence requires $\mathcal{E}_1$ to remain below the chosen tolerance for three consecutive iterations.
Stagnation is detected when the lowest $\mathcal{E}_1$ in the last 500 iterations improves by less than 1\% on the lowest earlier value; this test is applied only after 500 iterations without a change in regularization strengths.
If the L-BFGS line search fails, the history is reset and a steepest-descent step is attempted.
The inversion stops if this step also fails to reduce the Lagrangian within the allowed trials.
The numerical settings used here are given in Sec.~\ref{sec:comp}.

%% file: computational_details.tex
\section{Computational Details}
\label{sec:comp}

Unless stated otherwise, all target and iKS calculations use the plane-wave mode of GPAW with a cutoff of 1000~eV.
This common high cutoff is used for accuracy and consistent comparisons within each system, although the cutoff can be tuned for individual systems (see, for example, Sec.~\ref{sec:si_si_cutoff} of the SI).

The PAW datasets are taken from the \texttt{gpaw-data} package, version 1.2.1, generated with LDA for the LDA targets and with PBE~\cite{pbe} for the SCAN~\cite{scan2015}, HSE06~\cite{hse06}, HF, and CCSD targets; each inversion uses the same setups as its target.
The numbers of valence electrons per atom are 4 (Si), 3 (Li), 7 (F), 10 (Mg), 6 (O), 11 (Cu), and 8 (Fe).
The exceptions are Li, for which LDA and PBE setups were generated that include the 1s electrons in the valence with the cutoff radius 1.5~Bohr, and the H atoms of C$_3$H$_8$, which use all-electron setups without PAW corrections.
The calculation scripts, generated basis sets and PAW setups have been deposited in the accompanying Zenodo archive~\cite{iks_zenodo}.

\paragraph*{Periodic systems.}
Si (diamond), LiF and MgO (rock salt), and Cu (fcc) are described in their primitive cells with zero-point-corrected experimental lattice constants~\cite{lc20} of 5.421, 3.972, 4.189, and 3.595~\AA, respectively.
Ferromagnetic Fe (bcc) has a lattice constant of 2.866~\AA.
The Brillouin zone is sampled with a $\Gamma$-centered $12\times12\times12$ $k$-point mesh.
Fermi-Dirac smearing widths are 0.1~eV for Si and Cu, 0.05~eV for LiF and MgO, and 0.2~eV for Fe, with the same widths used in the target and iKS calculations.
The iKS calculations include 16 bands per $k$ point and spin channel.

\paragraph*{Molecular systems.}
C$_3$H$_8$ and O$_2$ are placed in boxes with 6.5~\AA{} of vacuum (the C are 7.1~\AA{} from the closest cell face); the O$_2$ bond length is 1.246~\AA{} taken from the G2 database~\cite{g2}, and the C$_3$H$_8$ geometry is taken from Ref.~\cite{Gao2024}.
The LDA target and iKS calculations use 18 bands for C$_3$H$_8$ and 16 for O$_2$.
For O$_2$, these calculations also use Fermi-Dirac smearing with a width of 0.1~eV.

CCSD targets use GPAW HF references optimized by direct minimization with integer occupations~\cite{etdm2021}: spin-restricted for C$_3$H$_8$ and unrestricted triplet for O$_2$.
The initial orbitals are constructed from LCAO spaces combining PBE single-zeta orbitals with numerical aug-cc-pVTZ (C, O) and cc-pVTZ (H) functions~\cite{dunning1989,kendall1992}, omitting frozen C and O 1s contractions (267 orbitals for C$_3$H$_8$; 98 per spin for O$_2$).
The Gaussian functions are truncated at $10^{-3}$ (O) and $5\times10^{-3}$ (C), resulting in maximum radii of 6.2 and 6.7~\AA, respectively.

The one- and two-electron integrals are evaluated in GPAW in the plane-wave basis with PAW one-center corrections, compensation charges, and Wigner-Seitz Coulomb truncation~\cite{sundararaman2013}.
The one-body operator is obtained by subtracting valence-valence Coulomb and exchange contributions from the HF Fock matrix, retaining frozen-core electrostatics and exchange.
Restricted and unrestricted CCSD calculations in PySCF correlate 20 and 12 valence electrons for C$_3$H$_8$ and O$_2$, respectively.
The resulting one-particle density matrices are used to construct both PAW target components [Eq.~\eqref{eq:target_components}].

EOM-IP-CCSD calculations in the same orbital spaces provide vertical ionization energies for comparison with iKS@CCSD eigenvalues~\cite{stanton1994}.
For O$_2$, the lowest-energy spin-up and spin-down ionizations leave O$_2^+$ in its doublet ground state and a quartet excited state, respectively~\cite{baerends2004openshell}.

\paragraph*{Inversion settings.}
The KS equations are solved with the Davidson eigensolver~\cite{davidson1975}, using 3--5 inner iterations per self-consistency step.
For HF, HSE06, and CCSD targets, the initial xc potential components are obtained from the LDA--Fermi-Amaldi mixture of Appendix~\ref{app:initial_guess}, with $\alpha_{\mathrm{FA}}=1$ and $\epsilon=10^{-2}$~Bohr$^{-3}$.
For LDA and SCAN targets, the initial potentials are the LDA exchange and LDA xc potentials, respectively.

The smooth-density weights in Eq.~\eqref{eq:objective} are $w_\sigma=1/(\tilde n_{\mathrm{t},\sigma}+10^{-6})$ for Si, LiF, MgO, and C$_3$H$_8$, $w_\sigma=1/(\sum_{\sigma'}\tilde n_{\mathrm{t},\sigma'}+10^{-6})$ for O$_2$, and $w_\sigma=1$ for Cu and Fe, with densities in Bohr$^{-3}$.
All one-center weights are $w^a_\sigma=1$.
The unoccupied bands improve the initial guess for the adjoints obtained from the orbital expansion (Appendix~\ref{app:orbital_expansion}), before refinement with MINRES.
MINRES uses a relative tolerance of $10^{-12}$ and a degeneracy tolerance of $\delta\varepsilon=10^{-3}$~Ha.
The L-BFGS optimizer retains 10 steps and allows at most 20 line-search trials per step, with a convergence tolerance of $\mathcal{E}_1=10^{-5}$.

All four regularization strengths start at $10^{-4}$ and are multiplied every 50 iterations by decay factors $\gamma_j$ until they reach their floors $\lambda_j^{\min}$.
The decay factors are $\gamma_{\mathrm{s}}=0.75$ and $\gamma_{\mathrm{b}, \mathrm{c},\mathrm{t}}=0.95$, with $\lambda^{\min}_{\mathrm{b}, \mathrm{c},\mathrm{t}}=10^{-6}$ and $\lambda^{\min}_{\mathrm{s}}=10^{-9}$ ($10^{-8}$ for Fe).
The initial L-BFGS step scale is 1.0 for Si and O$_2$ runs, and 0.1 for the other runs and the O$_2$ CCSD continuation.
The strengths and penalty values at the end of each inversion are listed in Table~\ref{tab:si_regularization} of the SI.

%% file: results.tex
\section{Results and Discussion}
\label{sec:results}

We apply the inversion to five periodic solids, Si, LiF, MgO, Cu, and Fe, and two molecules, C$_3$H$_8$ and O$_2$.
The solids span covalent, ionic, and metallic bonding, with Fe also testing spin polarization.
The molecules extend the tests to correlated target densities in spin-paired and spin-polarized systems.
We focus on the reconstructed all-electron potential $v_{xc,\sigma}$ [Eq.~\eqref{eq:paw_ae_xc_potential}] and the resulting band structures and molecular energy levels.
LDA targets provide a benchmark with a known local xc potential.
For SCAN, HSE06, and HF, we reconstruct local potentials from densities generated by gKS operators.
For the molecules, we also reconstruct local potentials from correlated CCSD densities.
Unless stated otherwise, real-space potentials and molecular iKS eigenvalues retain their inversion constants.
The absolute core-well minima depend strongly on the core regularization, but their relative differences remain useful for comparing inversions performed with the same regularization.

\subsection{Density recovery and LDA validation}

Table~\ref{tab:density_errors} summarizes the density recovery for all 26 inversions.
The total $L^1$ error per valence electron, $\mathcal{E}_1$ [Eq.~\eqref{eq:l1_error}], lies between $9.8\times10^{-6}$ and $2.4\times10^{-4}$.
For LiF, MgO, Cu, and both molecules, every target is recovered with $\mathcal{E}_1\le5.0\times10^{-5}$.
The largest residuals occur for the HF targets of Si and Fe, whereas the molecular HF and CCSD targets yield comparable errors of $3.9$--$5.0\times10^{-5}$.
The one-center terms contribute up to 70\% of the periodic density error (Table~\ref{tab:si_density_errors}).
Eight inversions meet the prescribed $10^{-5}$ stopping criterion; the others stop on stagnation or line-search failure (Table~\ref{tab:si_iterations}).
Figure~\ref{fig:si_l1_history} shows the convergence histories.
The larger residual for the HF target of Si persists when thermal smearing is reduced (Table~\ref{tab:si_si_smearing}).
We attribute the larger residual to competition between the regularization penalties and density-error minimization (Table~\ref{tab:si_noreg_density}).

\begin{table}[!htb]
	\caption{Total $L^1$ density error per valence electron, $\mathcal{E}_1$ [Eq.~\eqref{eq:l1_error}], for each target density, reported in units of $10^{-5}$.}
	\label{tab:density_errors}
	\centering
	\begin{ruledtabular}
		\begin{tabular}{l*{4}{d{2.2}}}
			\multicolumn{5}{l}{\textit{Periodic systems}}                                                                        \\
			System     & \multicolumn{1}{c}{LDA} & \multicolumn{1}{c}{SCAN} & \multicolumn{1}{c}{HSE06} & \multicolumn{1}{c}{HF} \\
			\colrule
			Si         & 0.98                    & 3.68                     & 5.62                      & 24.24                  \\
			LiF        & 1.01                    & 2.66                     & 1.00                      & 4.36                   \\
			MgO        & 1.00                    & 2.36                     & 0.99                      & 3.70                   \\
			Cu         & 1.00                    & 1.71                     & 2.40                      & 4.98                   \\
			Fe         & 3.42                    & 10.73                    & 5.43                      & 14.44                  \\
			\colrule
			\multicolumn{5}{l}{\textit{Molecular systems}}                                                                       \\
			System     & \multicolumn{1}{c}{LDA} & \multicolumn{1}{c}{HF}   & \multicolumn{1}{c}{CCSD}  &                        \\
			\colrule
			C$_3$H$_8$ & 0.99                    & 3.96                     & 3.92                      &                        \\
			O$_2$      & 1.00                    & 4.21                     & 4.97                      &                        \\
		\end{tabular}
	\end{ruledtabular}
\end{table}

\begin{figure*}[!t]
	\centering
	\includegraphics[width=\textwidth]{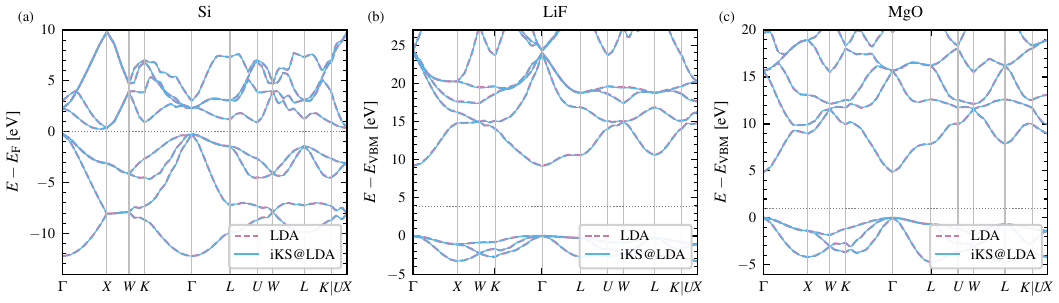}
	\caption{LDA band structures of (a) Si, (b) LiF, and (c) MgO from the target calculations (dashed) and the corresponding iKS potentials (solid). Energies are relative to the Fermi level for Si and to the valence-band maximum for LiF and MgO.}
	\label{fig:lda_bandstructures}
\end{figure*}

For Si, LiF, and MgO, the inverted band structures closely match the targets across both the occupied and unoccupied bands (Fig.~\ref{fig:lda_bandstructures}).
The inversion accurately recovers the LDA gaps, with deviations of only $0.004$, $0.064$, and $0.002$~eV, respectively (Table~\ref{tab:bandgaps}).
This agreement shows that the recovered potentials reproduce the band dispersions as well as the target densities.
For the molecules, the spacings among the three highest occupied levels within each spin channel agree with LDA to within $0.02$~eV (Table~\ref{tab:molecular_eigenvalues}).
The reconstructed $v_{xc,\sigma}$ reproduces the main features of the LDA profiles (Figs.~\ref{fig:si_si}--\ref{fig:si_fe_lda} and Table~\ref{tab:si_lda_core_wells}).

\subsection{Periodic systems}

\subsubsection{Spatial structure of the local potentials}
\label{sec:paw_decomposition}

\begin{figure}[!htb]
	\centering
	\includegraphics[width=\columnwidth,trim=0 0 -24bp 0]{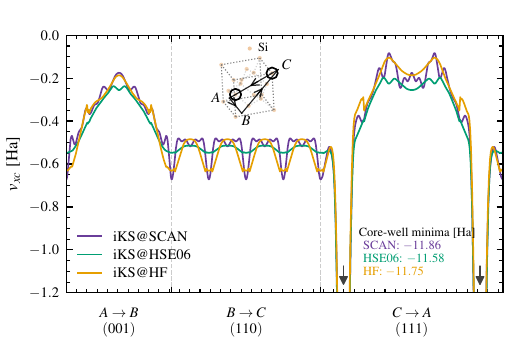}
	\caption{Reconstructed $v_{xc,\sigma}$ of Si along the path shown in the inset. Minor ticks on the horizontal axes mark 1~Bohr intervals along the paths.}
	\label{fig:si_ae_potential}
\end{figure}

\begin{figure}[!htb]
	\centering
	\includegraphics[width=\columnwidth,trim=0 0 -24bp 0]{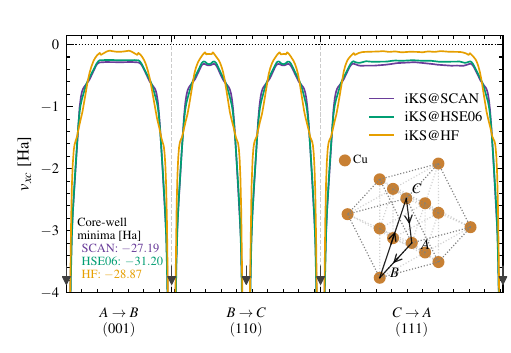}
	\caption{Reconstructed $v_{xc,\sigma}$ of Cu along the path shown in the inset. Minor ticks on the horizontal axes mark 1~Bohr intervals along the paths.}
	\label{fig:cu_ae_potential}
\end{figure}

\begin{figure*}[!t]
	\centering
	\subfloat{\includegraphics[width=\columnwidth]{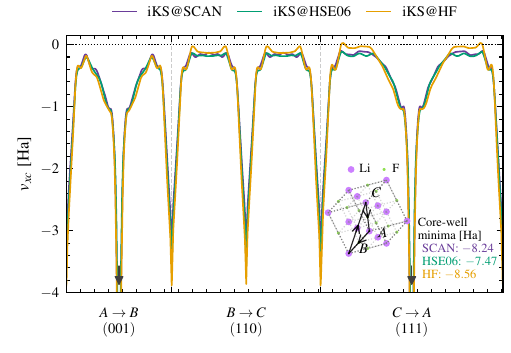}\label{fig:lif_ae_potential}}
	\hfill
	\subfloat{\includegraphics[width=\columnwidth]{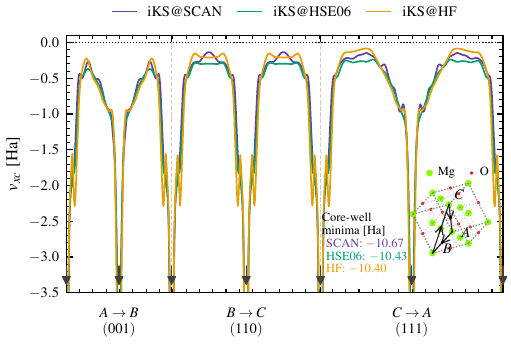}\label{fig:mgo_ae_potential}}
	\caption{Reconstructed $v_{xc,\sigma}$ of the ionic solids LiF (left) and MgO (right) along the paths shown in the insets. Minor ticks on the horizontal axes mark 1~Bohr intervals along the paths.}
	\label{fig:ionic_ae_potentials}
\end{figure*}

\begin{figure*}[!t]
	\centering
	\includegraphics[width=\linewidth]{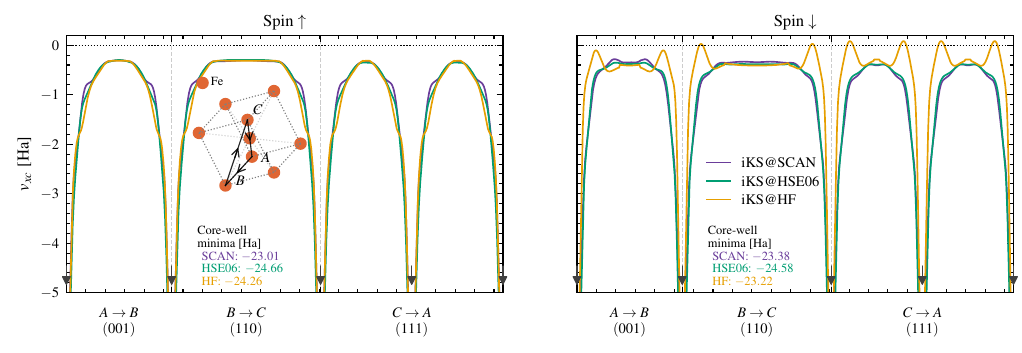}
	\caption{Reconstructed $v_{xc,\sigma}$ of Fe for the spin-up (left) and spin-down (right) channels. Minor ticks on the horizontal axes mark 1~Bohr intervals along the paths.}
	\label{fig:fe_ae_potential}
\end{figure*}

Figures~\ref{fig:si_ae_potential}--\ref{fig:fe_ae_potential} compare $v_{xc,\sigma}$ obtained from SCAN, HSE06, and HF densities along the paths shown in the insets.
These paths are similar to those used in Refs.~\cite{chen2021density,matguarantee}.
Minor ticks on the horizontal axes mark 1~Bohr intervals along the paths.
Core-well minima are listed in Ha, and arrows indicate wells extending below the displayed range.

For covalent Si [Fig.~\ref{fig:si_ae_potential}], the HSE06-density potential varies smoothly between the atomic wells, whereas the SCAN and HF inversions show additional structure along the $(110)$ and $(111)$ segments.
The HF-density potential has pronounced minima in the bonding region, while the SCAN-density potential exhibits oscillations similar to those reported in Ref.~\cite{yang2016} using the KLI approximation~\cite{kli}.
These oscillations have been attributed to sharp spatial variations in the functional derivatives arising from SCAN's interpolation function and the associated grid sensitivity.
Consistent with this grid sensitivity, the SCAN oscillations in Si are weaker at 400~eV than at 1000~eV, although they remain visible.
A smoother potential is obtained from the r$^2$SCAN~\cite{r2scan} target (Fig.~\ref{fig:si_si_cutoff} in the SI).

For Cu [Fig.~\ref{fig:cu_ae_potential}], the three reconstructed potentials have similar shapes, with deep atomic minima and broad, nearly flat interstitial regions.
The HF-density potential shows more pronounced shoulders and lies slightly above the SCAN- and HSE06-density potentials between the atoms.

For ionic LiF and MgO [Fig.~\ref{fig:ionic_ae_potentials}], all three reconstructed potentials have narrower cation-centered wells and broader anion-centered wells, separated by interstitial maxima.
Relative to the interstitial midpoint along $(111)$, the HF target gives the deepest anion-centered minima in both solids.
Along $(110)$, the SCAN-density potential has a pronounced central maximum between Mg sites in MgO, whereas the LiF profile is flatter and shows several smaller oscillations.
The HSE06- and HF-density potentials instead dip at the center, more strongly for HF, where the midpoint lies below the adjacent shoulders by $0.11$~Ha in LiF and $0.06$~Ha in MgO.
The HF-density potential also shows the largest contrast between the interstitial midpoints along $(110)$ and $(111)$, differing by $0.10$~Ha for LiF and $0.13$~Ha for MgO.
In MgO, the SCAN-density potential additionally exhibits small oscillations near the O sites along $(111)$.
The sharp toothlike features near the Mg sites in iKS@HF are less pronounced without regularization [Fig.~\ref{fig:si_noreg_ae_pbehf}(e) in the SI], but similar features also appear in HSE06.

In ferromagnetic Fe [Fig.~\ref{fig:fe_ae_potential}], the majority-spin profiles share broad interstitial maxima, with more pronounced shoulders for the SCAN target.
The HF-density potential develops pronounced minority-spin peaks about $1$~Bohr from the nuclei, most prominently along $(110)$ and $(111)$.
In local exact-exchange potentials, atomic shell structure appears as intershell maxima arising from a shell-dependent response contribution~\cite{wang1990,gritsenko1995}.
The minority-spin peaks resemble this structure and those in the Fe OEP potentials~\cite{kotani1998}, although they occur farther from the nuclei here.
The smooth PS profile already has maxima near $0.8$~Bohr [Fig.~\ref{fig:si_fe}(a)]; the atomic correction enhances them and shifts them outward.
Around $1$~Bohr, the HF atomic correction $v^a_{xc,\downarrow}-\tilde v^a_{xc,\downarrow}$ is positive, whereas the majority-spin correction is negative [Fig.~\ref{fig:si_fe_lda}(e)].
The target spin moments of $2.62$ (SCAN), $2.81$ (HSE06), and $3.69$~$\mu_B$ (HF) per primitive cell are reproduced within $1.3\times10^{-4}$~$\mu_B$.

The detailed shapes of $v_{xc,\sigma}$ near PAW-sphere boundaries should be interpreted with care.
Small changes in the partition between the smooth and one-center components can alter these shapes while leaving the PAW Hamiltonian and density numerically equivalent.
The component matching remains approximate: the largest final tie mismatch is $256$~mHa for the HF target of Cu (Table~\ref{tab:si_regularization}), compared with values below $1.5$~mHa for the LDA and PBE reference potentials (Table~\ref{tab:si_tie_mismatch}).

\subsubsection{Band structures and band gaps}
\label{sec:bandgaps_solids}

\begin{figure*}[!t]
	\centering
	\includegraphics[width=\textwidth]{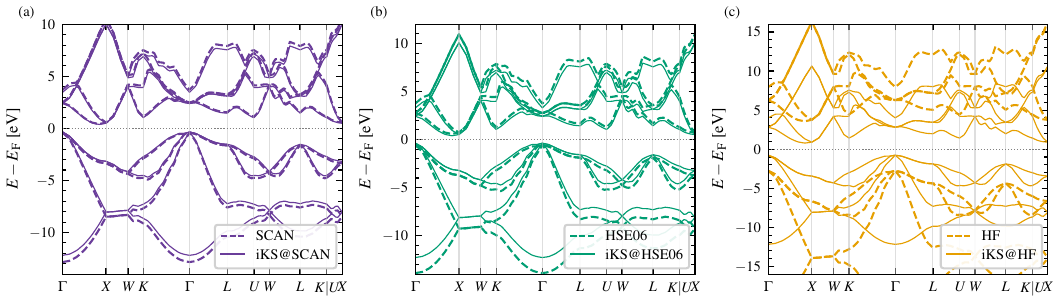}
	\caption{Band structures of Si from the (a) SCAN, (b) HSE06, and (c) HF targets (dashed) and the corresponding local iKS potentials (solid). Energies are relative to the Fermi level.}
	\label{fig:si_bandstructure}
\end{figure*}

\begin{figure*}[!t]
	\centering
	\includegraphics[width=\textwidth]{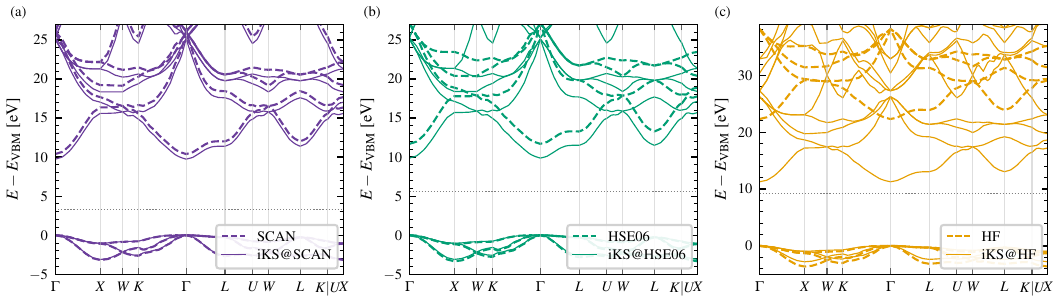}
	\caption{Band structures of LiF from the (a) SCAN, (b) HSE06, and (c) HF targets (dashed) and the corresponding local iKS potentials (solid). Energies are relative to the valence-band maximum.}
	\label{fig:lif_bandstructure}
\end{figure*}

\begin{figure*}[!t]
	\centering
	\includegraphics[width=\textwidth]{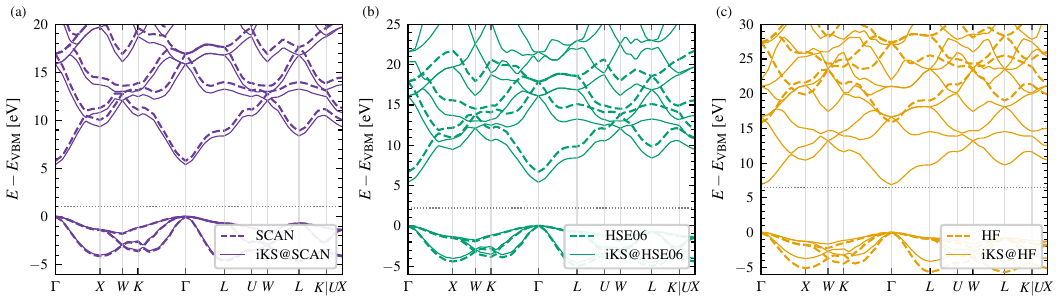}
	\caption{Band structures of MgO from the (a) SCAN, (b) HSE06, and (c) HF targets (dashed) and the corresponding local iKS potentials (solid). Energies are relative to the valence-band maximum.}
	\label{fig:mgo_bandstructure}
\end{figure*}

We next compare the target gKS and local iKS band structures for Si, LiF, and MgO (Figs.~\ref{fig:si_bandstructure}--\ref{fig:mgo_bandstructure}).
Table~\ref{tab:bandgaps} lists the corresponding gaps.
In all three solids, inversion reduces the gKS gap, with the reduction increasing as the target operator becomes more nonlocal from SCAN through HSE06 to HF.
The SCAN- and HSE06-density local gaps differ by only $0.05$, $0.14$, and $0.02$~eV for Si, LiF, and MgO, respectively, compared with $0.34$, $1.30$, and $0.91$~eV between the target gaps.
The similar local gaps suggest that the larger gKS gaps mainly reflect nonlocal exchange rather than differences in the underlying densities.
This interpretation is consistent with the PBE-like local gaps obtained from rSCAN~\cite{rSCAN} and hybrid densities in weakly correlated solids~\cite{lfxbandgaps}.
For MgO, the iKS@HSE06 potential also closely follows PBE evaluated on the HSE06 density, with additional dips near the Mg sites resembling weaker versions of those in iKS@HF [Fig.~\ref{fig:si_mgo_pbe_hse06} in the SI].

The iKS@HF band gaps are $11.28$~eV for LiF and $6.89$~eV for MgO, close to the corresponding PAW exact-exchange OEP values of $11.33$ and $6.64$~eV~\cite{klimes2014}.
For Si, the indirect gap is $1.55$~eV in iKS@HF, compared with $1.16$~eV from a plane-wave OEP calculation~\cite{hollins2012}.

\begin{table*}[!t]
	\caption{Band gaps, in eV, of the target calculations and the corresponding local iKS potentials. LDA is a KS calculation; SCAN, HSE06, and HF are treated in the gKS framework.}
	\label{tab:bandgaps}
	\centering
	\begin{ruledtabular}
		\begin{tabular}{l*{8}{d{2.2}}}
			       & \multicolumn{2}{c}{LDA}    & \multicolumn{2}{c}{SCAN} & \multicolumn{2}{c}{HSE06}  & \multicolumn{2}{c}{HF}                                                                                                                \\
			\cline{2-3}\cline{4-5}\cline{6-7}\cline{8-9}
			System & \multicolumn{1}{c}{Target} & \multicolumn{1}{c}{iKS}  & \multicolumn{1}{c}{Target} & \multicolumn{1}{c}{iKS} & \multicolumn{1}{c}{Target} & \multicolumn{1}{c}{iKS} & \multicolumn{1}{c}{Target} & \multicolumn{1}{c}{iKS} \\
			\colrule
			Si     & 0.46                       & 0.47                     & 0.81                       & 0.72                    & 1.15                       & 0.77                    & 6.35                       & 1.55                    \\
			LiF    & 9.20                       & 9.14                     & 10.39                      & 9.73                    & 11.69                      & 9.87                    & 22.32                      & 11.28                   \\
			MgO    & 4.84                       & 4.84                     & 5.79                       & 5.39                    & 6.70                       & 5.41                    & 15.85                      & 6.89                    \\
		\end{tabular}
	\end{ruledtabular}
\end{table*}

Inversion also modifies the occupied bands.
The upper valence-band widths decrease from $5.69$ to $4.15$~eV for MgO and from $3.64$ to $2.80$~eV for LiF upon inversion of the HF densities.
For Cu, the $d$ bands move closer to the Fermi level after inversion of the HSE06 and, especially, HF densities (Fig.~\ref{fig:si_metal_bandstructures}).
For Fe, inversion shifts the occupied majority-spin $d$ bands upward and reduces their separation from the minority-spin $d$ bands, most strongly for HF, while preserving the target spin moment (Fig.~\ref{fig:si_metal_bandstructures}).

\subsection{Molecular systems}

\subsubsection{HF- and CCSD-density potentials}

\begin{figure*}[!t]
	\centering
	\includegraphics[width=2\columnwidth]{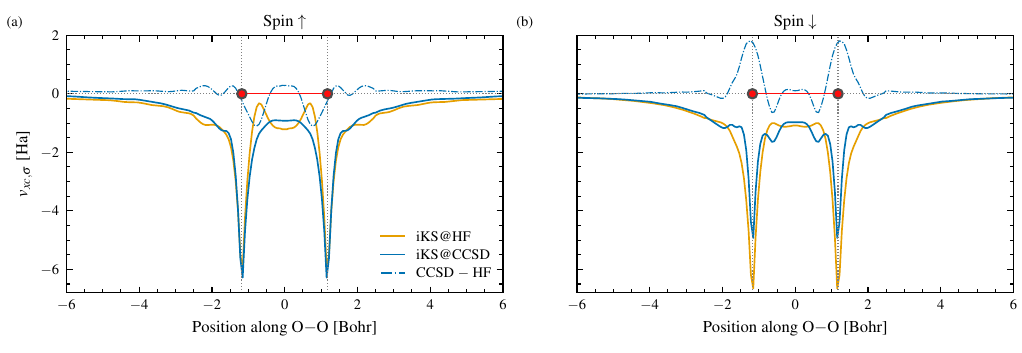}
	\caption{Reconstructed $v_{xc,\sigma}$ of O$_2$ along the molecular axis for the (a) spin-up and (b) spin-down channels. Dash-dotted lines show the CCSD$-$HF differences.}
	\label{fig:o2_ae_potential}
\end{figure*}

\begin{figure}[!htb]
	\centering
	\includegraphics[width=\columnwidth,trim=0 0 -24bp 0]{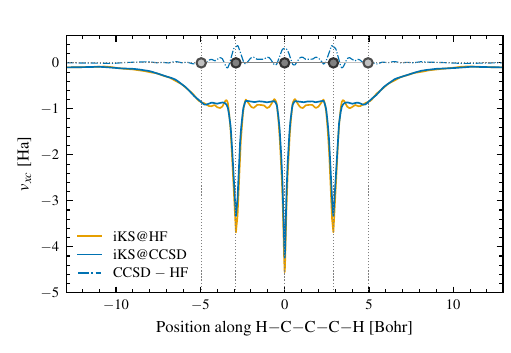}
	\caption{Reconstructed $v_{xc,\sigma}$ of C$_3$H$_8$ along the H--C--C--C--H path, with the C (dark gray) and H (light gray) positions marked. The dash-dotted line shows the CCSD$-$HF difference.}
	\label{fig:propane_ae_potential}
\end{figure}

For C$_3$H$_8$ and O$_2$, the HF and CCSD target densities differ by $1.52\times10^{-2}$ and $3.39\times10^{-2}$ per valence electron, respectively, using the measure in Eq.~\eqref{eq:l1_error}.
The errors in reproducing the CCSD densities are only 0.26\% and 0.15\% of the corresponding HF--CCSD differences.
The inversion is therefore accurate enough to distinguish the density changes introduced by CCSD from the numerical inversion errors.
The resulting $v_{xc,\sigma}$ is shown in Figs.~\ref{fig:o2_ae_potential} and~\ref{fig:propane_ae_potential}.

The O$_2$ potentials show larger differences between the HF and CCSD targets (Fig.~\ref{fig:o2_ae_potential}).
Relative to the mean potential at the two axis points $4$~Bohr from the bond midpoint, the bond-center potential is less attractive for the CCSD target by $0.19$~Ha in the majority-spin channel and $0.07$~Ha in the minority-spin channel.
The minority-spin difference also has pronounced extrema near the O atoms.
The deeper minority-spin iKS@HF potential of O$_2$ can be attributed to incomplete matching between the smooth and one-center PS components ($\max_a|\Delta E^a_\downarrow|=60.7$~mHa).
Near the nuclei, $\tilde{v}^a_{xc,\downarrow}$ approaches zero, leaving the approximately $-0.6$~Ha contribution from $\tilde{v}_{xc,\downarrow}$ uncancelled (Fig.~\ref{fig:si_o2_atomic}).

The HF- and CCSD-density potentials of C$_3$H$_8$ have similar profiles, with the largest differences around the C atoms (Fig.~\ref{fig:propane_ae_potential}).
Their outer regions are more attractive than the LDA potential shown in Fig.~\ref{fig:si_propane}(b).
Both potentials show an asymptotic barrier~\cite{dellasala2002asymptotic} near $7.5$~Bohr along the normal to the C--C--C plane (Fig.~\ref{fig:si_propane_barrier}).

The HF--CCSD potential differences include density relaxation, so they are not correlation potentials at a fixed density~\cite{schipper1998rdm,rks,mrks}.
In the immediate nuclear region, $\pm5$~Ha perturbations confined to radii $R\le0.02$~Bohr around the O nuclei increase the density objective by at most a factor of $2.3$, illustrating the weak constraint on the potential at the nuclei (Fig.~\ref{fig:si_core_bumps} and Table~\ref{tab:si_core_bumps}).

\subsubsection{Orbital energies and ionization potentials}

\begin{table*}[!t]
	\caption{Highest occupied orbital energies, in eV, from the target calculations and iKS potentials in their original potential references. The CCSD references are negated EOM-IP-CCSD vertical ionization energies; negated experimental values are also listed. The reported O$_2$ levels have occupations above 0.5 per spin.}
	\label{tab:molecular_eigenvalues}
	\centering
	\begin{ruledtabular}
		\begin{tabular}{ll*{7}{d{3.2}}}
			                     &                          & \multicolumn{2}{c}{LDA}    & \multicolumn{2}{c}{HF}  & \multicolumn{2}{c}{CCSD}   &                                                                                                                            \\
			\cline{3-4}\cline{5-6}\cline{7-8}
			System               & Orbital                  & \multicolumn{1}{c}{Target} & \multicolumn{1}{c}{iKS} & \multicolumn{1}{c}{Target} & \multicolumn{1}{c}{iKS} & \multicolumn{1}{c}{EOM-IP} & \multicolumn{1}{c}{iKS} & \multicolumn{1}{c}{Expt.\footnotemark[3]} \\
			\colrule
			C$_3$H$_8$           & HOMO                     & -7.53                      & -7.07                   & -12.51                     & -11.34                  & -11.90                     & -10.81                  & -11.51                                    \\
			                     & HOMO$-$1                 & -7.91                      & -7.45                   & -12.75                     & -11.62                  & -11.96                     & -11.08                  & \multicolumn{1}{c}{\footnotemark[4]}      \\
			                     & HOMO$-$2                 & -7.98                      & -7.51                   & -12.75                     & -11.65                  & -12.05                     & -11.10                  & \multicolumn{1}{c}{\footnotemark[4]}      \\
			\colrule
			O$_2$ ($\uparrow$)   & HOMO\footnotemark[1]     & -7.15                      & -6.68                   & -15.58                     & -14.16                  & -12.42                     & -10.10                  & -12.30                                    \\
			                     & HOMO$-$2\footnotemark[2] & -13.35                     & -12.88                  & -20.45                     & -19.64                  & -17.60                     & -16.22                  & \multicolumn{1}{c}{}                      \\
			\colrule
			O$_2$ ($\downarrow$) & HOMO\footnotemark[1]     & -11.63                     & -10.96                  & -15.17                     & -14.56                  & -16.43                     & -14.85                  & -16.7                                     \\
			                     & HOMO$-$2                 & -12.57                     & -11.88                  & -18.86                     & -16.78                  & -18.02                     & -16.25                  & \multicolumn{1}{c}{}                      \\
		\end{tabular}
	\end{ruledtabular}
	\footnotetext[1]{Twofold degenerate (HOMO and HOMO$-$1).}
	\footnotetext[2]{The $\pi_u$ level, except for the HF target and iKS@HF, where the third-highest spin-up level is $3\sigma_g$; the EOM-IP-CCSD $3\sigma_g^{-1}$ ($\uparrow$) ionization energy is $19.34$~eV.}
	\footnotetext[3]{Vertical ionization energies from photoelectron spectroscopy: C$_3$H$_8$ and O$_2$ X\,$^2\Pi_g$ from Ref.~\onlinecite{kimura1981}, O$_2$ a\,$^4\Pi_u$ from Ref.~\onlinecite{baltzer1992}.}
	\footnotetext[4]{Not resolved; these ionizations fall within the first photoelectron band of C$_3$H$_8$.}
\end{table*}

Table~\ref{tab:molecular_eigenvalues} lists the highest occupied iKS eigenvalues alongside the target LDA and HF levels and the negated EOM-IP-CCSD and experimental vertical ionization energies.
The LDA inversions reproduce the listed level spacings within each spin channel to within $0.02$~eV, with nearly constant upward shifts of the eigenvalues.
These shifts are about $0.46$~eV for C$_3$H$_8$ and differ between the two O$_2$ spin channels: $0.47$~eV for spin up and $0.68$~eV for spin down.

Our finite-cell inversions do not fix a common vacuum level, so the core reference and initial potential can shift the eigenvalues.
We therefore compare level spacings within each spin channel, which are unaffected by constant shifts.
Comparisons with ionization energies or between spin channels require the potentials to be aligned to a common asymptotic reference~\cite{baerends2004openshell,gorling-openshell}.

For an exact finite-system KS potential with the appropriate asymptotic reference, $\varepsilon_H=-I$, while deeper occupied levels have no corresponding general equality~\cite{chong2002,baerends2016}.
Recent inverse gKS calculations have nevertheless yielded deeper occupied eigenvalues in good agreement with negated vertical ionization energies from high-level wave function methods~\cite{gavini2026}.

For C$_3$H$_8$, HOMO$-$1 and HOMO$-$2 lie $0.28$ and $0.29$~eV below the HOMO in iKS@CCSD.
These spacings are larger than the EOM-IP-CCSD values of $0.06$ and $0.15$~eV, respectively.

For O$_2$, the minority-spin HOMO--HOMO$-$2 spacing decreases from $2.22$~eV in iKS@HF to $1.40$~eV in iKS@CCSD.
This brings it closer to the EOM-IP-CCSD value of $1.59$~eV.
The majority-spin $\pi_g$--$\pi_u$ spacing in iKS@CCSD remains close to LDA ($6.12$ versus $6.20$~eV), above the EOM-IP-CCSD value of $5.18$~eV.

%% file: summary.tex
\section{Conclusions}
\label{sec:conclusion}

We have presented a Kohn-Sham inversion method within the PAW framework and implemented it in GPAW.
The method reformulates PDE-CO to treat the smooth and one-center density contributions consistently, with adjoint equations that account for the PAW overlap operator, degeneracies, and occupation response.
It applies to periodic solids and molecules, including spin-polarized systems, and accepts target densities from both density functional and correlated wave function calculations.
Across 26 inversions for five solids and two molecules, the total $L^1$ density error per valence electron ranges from $9.8\times10^{-6}$ to $2.4\times10^{-4}$.
The LDA tests recover the main features of the known local potentials, band structures, and molecular level spacings.

For Si, LiF, and MgO, the local potentials obtained from SCAN and HSE06 densities yield similar band gaps despite the larger differences between the target gKS gaps.
Inversion of the HF densities gives substantially smaller gaps and narrower upper valence bands in the ionic solids.
The molecular calculations resolve the density changes between HF and CCSD and their effects on the local xc potentials, including the spin-dependent changes in the bonding region of O$_2$.
Both the HF- and CCSD-density potentials of C$_3$H$_8$ exhibit an asymptotic barrier along the normal to the C--C--C plane.

Regularization is essential because the finite PAW representation leaves some potential variations weakly constrained by the density.
Accurate density recovery therefore requires care when interpreting the detailed potential shapes near nuclei and augmentation-sphere boundaries.
The matching between smooth and one-center potentials remains approximate, and the finite-cell molecular calculations require a consistent asymptotic reference before absolute eigenvalues can be compared with ionization energies.
Improving this matching and the treatment of molecular asymptotic regions are natural directions for further work.
Future work will also explore PAW-based auxiliary-field quantum Monte Carlo~\cite{taheridehkordi2023paw} as a source of accurate correlated target densities for solids.
The implementation provides a practical route to local potentials from a range of target densities within a common PAW framework, supporting the assessment and development of xc approximations for solids and molecules.

%% file: appendix.tex
\appendix

\section{PAW transformation and target components}
\label{app:paw}
The PAW transformation is \cite{blochl1994,blochl2003}
\begin{equation}
	\hat{T}=1+\sum_a\sum_i
	\left(\altket{\phi_i^a}-\altket{\tilde{\phi}_i^a}\right)\altbra{\tilde{p}_i^a}.
	\label{eq:paw_transform}
\end{equation}
The partial waves are centered on their nuclei and coincide outside their augmentation spheres; the projectors satisfy $\altbraket{\tilde{p}_i^a}{\tilde{\phi}_j^a}=\delta_{ij}$.
Practical setups use a finite partial-wave basis.
The partial-wave product difference entering the density correction is
\begin{equation}
	\funcr{\Delta^a_{i_1i_2}}=\funcr{\phi^{a}_{i_1}}\funcr{\phi^a_{i_2}}
	-\funcr{\tilde{\phi}^{a}_{i_1}}\funcr{\tilde{\phi}^a_{i_2}}.
\end{equation}
The transformed Hamiltonian takes the form \cite{GPAW1,GPAW2,paw2010,GPAW2024}
\begin{equation}
	\hat{\tilde{H}}_\sigma=-\frac{1}{2}\nabla^2+\tilde{v}_{s\sigma}
	+\sum_a\sum_{i_1i_2}\altket{\tilde{p}_{i_1}^a}
	\Delta H^a_{\sigma i_1i_2}\altbra{\tilde{p}_{i_2}^a}.
	\label{eq:PAWHam}
\end{equation}
Here, $\tilde{v}_{s\sigma}$ contains the smooth electrostatic, xc, and local setup potentials; $\Delta H^a_\sigma$ contains the one-center corrections, including the kinetic contribution.
The electrostatic terms also depend on so-called compensation charges which effectively electrostatically decouple augmentation regions of different atoms.

\subsection{Reconstructing atomic density matrix}
\label{app:reconstruct}
Let
$P^{\text{t}}_{nm\mathbf{k}\sigma}=\langle\hat{c}^{\dagger}_{n\mathbf{k}\sigma}\hat{c}_{m\mathbf{k}\sigma}\rangle$
be the target one-particle density matrix, assumed to be block diagonal in $\mathbf{k}$ and $\sigma$.
Here, $\hat{c}^{\dagger}_{n\mathbf{k}\sigma}$ creates an electron in the corresponding reference orbital.
The target components are
\begin{equation}
	\begin{aligned}
		\funcr{\tilde{n}_{\text{t},\sigma}}
		 & =\sum_{nm\mathbf{k}}
		\funcr{\tilde{\psi}^{\mathrm{ref}*}_{n\mathbf{k}\sigma}}
		P^{\text{t}}_{nm\mathbf{k}\sigma}
		\funcr{\tilde{\psi}^{\mathrm{ref}}_{m\mathbf{k}\sigma}}
		+\frac{1}{2}\sum_a\funcr{\tilde{n}_c^a}, \\
		D^a_{\text{t},\sigma i_1i_2}
		 & =\sum_{nm\mathbf{k}}
		\altbraket{\tilde{\psi}^{\mathrm{ref}}_{n\mathbf{k}\sigma}}{\tilde{p}^a_{i_1}}
		P^{\text{t}}_{nm\mathbf{k}\sigma}
		\altbraket{\tilde{p}^a_{i_2}}{\tilde{\psi}^{\mathrm{ref}}_{m\mathbf{k}\sigma}}.
	\end{aligned}
	\label{eq:target_components}
\end{equation}
The reference orbitals use the same PAW transformation and are $\hat{S}$-orthonormal.

\section{The initial guess for the xc potentials}
\label{app:initial_guess}

For the LDA--Fermi--Amaldi (FA) initial guess used in Sec.~\ref{sec:comp}, the FA potential is $v_{\mathrm{FA}}=-v_H[n_{\mathrm{t}}]/N$, where $n_{\mathrm{t}}$ is the spin-summed target AE density and $N$ is the total electron number, including frozen cores.
Its PAW decomposition is obtained by adding compensation charges $\hat n^a_{\mathrm{t}}$ to both the smooth density and the PS one-center densities.
The one-center corrections therefore become $n^a_{\mathrm{t}}-(\tilde n^a_{\mathrm{t}}+\hat n^a_{\mathrm{t}})$, leaving the reconstructed AE density unchanged.
Following the PAW multipole expansion~\cite{paw2010,blochl2003,GPAW2,GPAW2024}, the compensation charges are
\begin{equation}
	\funcr{\hat n^a_{\mathrm{t}}}
	=\sum_L Q^a_{\mathrm{t},L}\funcr{\tilde g^a_L},
\end{equation}
where $L=(l,m)$, $\mathbf r_a=\vrr-\mathbf R^a$, and the localized functions $\tilde g^a_L$ satisfy
\begin{equation}
	\int r_a^l Y_L(\hat{\mathbf r}_a)\funcr{\tilde g^a_{L'}}\,\rd\vrr=\delta_{LL'}.
\end{equation}
The coefficients reproduce the multipole moments of $n^a_{\mathrm{t}}-\tilde n^a_{\mathrm{t}}$ (and the expansion is carried up to and including the quadrupole moment in practical implementations),
\begin{equation}
	\begin{aligned}
		Q^a_{\mathrm{t},L}
		 & =\sum_{\sigma i_1i_2}D^a_{\mathrm{t},\sigma i_1i_2}\Delta^a_{Li_1i_2}                            \\
		 & \quad+\frac{\delta_{L0}}{\sqrt{4\pi}}\int\left[\funcr{n_c^a}-\funcr{\tilde n_c^a}\right]\rd\vrr, \\
		\Delta^a_{Li_1i_2}
		 & =\int r_a^l Y_L(\hat{\mathbf r}_a)\funcr{\Delta^a_{i_1i_2}}\,\rd\vrr,
	\end{aligned}
\end{equation}
with real spherical harmonics $Y_L$ and $L=0$ denoting the monopole.
Unlike the compensation charges used in the electrostatic PAW Hamiltonian, these contain no nuclear contribution.
The component potentials are
\begin{equation}
	\begin{aligned}
		\tilde v_{\mathrm{FA}}   & = -\frac{1}{N}v_H\!\left[\tilde n_{\mathrm{t}}+\sum_a\hat n^a_{\mathrm{t}}\right], \\
		v^a_{\mathrm{FA}}        & = -\frac{1}{N}v_H[n^a_{\mathrm{t}}],                                               \\
		\tilde v^a_{\mathrm{FA}} & = -\frac{1}{N}v_H[\tilde n^a_{\mathrm{t}}+\hat n^a_{\mathrm{t}}].
	\end{aligned}
\end{equation}
The FA components are identical for both spin channels.

The LDA and FA components are mixed~\cite{invdft2025} according to
\begin{equation}
	\begin{aligned}
		\tilde v^{(0)}_{xc,\sigma}
		 & =\frac{\tilde n_{\mathrm{t}}}{\tilde n_{\mathrm{t}}+\epsilon}\tilde v^{\mathrm{LDA}}_{xc,\sigma}
		+\frac{\epsilon}{\tilde n_{\mathrm{t}}+\epsilon}\alpha_{\mathrm{FA}}\tilde v_{\mathrm{FA}},               \\
		v^{a,(0)}_{xc,\sigma}
		 & =\frac{n^a_{\mathrm{t}}}{n^a_{\mathrm{t}}+\epsilon}v^{a,\mathrm{LDA}}_{xc,\sigma}
		+\frac{\epsilon}{n^a_{\mathrm{t}}+\epsilon}\alpha_{\mathrm{FA}}v^a_{\mathrm{FA}},                         \\
		\tilde v^{a,(0)}_{xc,\sigma}
		 & =\frac{\tilde n^a_{\mathrm{t}}}{\tilde n^a_{\mathrm{t}}+\epsilon}\tilde v^{a,\mathrm{LDA}}_{xc,\sigma}
		+\frac{\epsilon}{\tilde n^a_{\mathrm{t}}+\epsilon}\alpha_{\mathrm{FA}}\tilde v^a_{\mathrm{FA}}.
	\end{aligned}
\end{equation}
The mixing weights use the spin-summed target densities without compensation charges, favoring LDA in high-density regions and FA in low-density regions.

The FA components are obtained from a grid Poisson equation for the smooth contribution and radial multipole Poisson equations for the atomic contributions.

\section{Orbital expansion of adjoint equations}
\label{app:orbital_expansion}
\label{app:derivations}
For fixed $\mathbf{k}$ and $\sigma$, let $\beta$ run over the $\hat{S}$-orthonormal KS bands.
For nondegenerate eigenvalues, write
\begin{equation}
	\funcr{p_\alpha}=\sum_\beta c_{\beta\alpha}\funcr{\tilde{\psi}_\beta},
	\qquad
	c_{\beta\alpha}=\altbra{\tilde{\psi}_\beta}\hat{S}\altket{p_\alpha}.
	\label{eq:adjoint_orbital_expansion}
\end{equation}
Projection of Eq.~\eqref{eq:adjoint_eq} onto $\altbra{\tilde{\psi}_\beta}$ gives
$(\varepsilon_\beta-\varepsilon_\alpha)c_{\beta\alpha}=f_\alpha V_{\beta\alpha}-u_\alpha\delta_{\beta\alpha}$,
where $V_{\beta\alpha}=\altbra{\tilde{\psi}_\beta}\hat{V}^{\text{diff}}_\sigma\altket{\tilde{\psi}_\alpha}$.
Together with Eq.~\eqref{eq:adjoint_gauge}, this yields
\begin{equation}
	\begin{aligned}
		c_{\beta\alpha}                   & =\frac{f_\alpha V_{\beta\alpha}}
		{\varepsilon_\beta-\varepsilon_\alpha},\qquad\beta\ne\alpha,                         \\
		\operatorname{Re}c_{\alpha\alpha} & =\frac{1}{2}\funcd{f_\alpha}{\varepsilon_\alpha}
		\left(\eta-V_{\alpha\alpha}\right).
	\end{aligned}
	\label{eq:adjoint_expansion_coefficients}
\end{equation}
The unconstrained imaginary part of $c_{\alpha\alpha}$ is set to zero; for fixed occupations, $c_{\alpha\alpha}=0$.
The sum over $\beta$ contains only bands, with no k-point weights.

The expansion is exact within a finite basis, such as a Gaussian basis, when the KS and adjoint equations use the same basis and all KS eigenvectors, including unoccupied states, are retained.
For the plane-wave solver, the initial expansion is truncated to the calculated states $\mathcal{B}$,
\begin{equation}
	\funcr{p^{(0)}_\alpha}=\sum_{\beta\in\mathcal{B}}
	c_{\beta\alpha}\funcr{\tilde{\psi}_\beta},
\end{equation}
as described in Sec.~\ref{sec:imp}.

\section{Block degeneracy formulation}
\label{app:degen}
Following Refs.~\cite{kzg-openshell,invdft2025}, we collect the $N_m$ equally occupied orbitals of each degenerate block into $\tilde{\Psi}_m$.
We suppress the common $\mathbf{k}\sigma$ indices and write $E_m=\varepsilon_{m\mathbf{k}\sigma}I_{N_m}$ and $f_m=\functional{f}{E_m,\mu}$.
Replacing the normalization constraints in Eq.~\eqref{eq:lagrangian} by
$\int\funcr{\tilde{\Psi}^\dagger_m}\hat{S}\funcr{\tilde{\Psi}_m}\,\rd\vrr=I_{N_m}$ gives
\begin{equation}
	\hat{\tilde{H}}_\sigma\funcr{P_m}-\hat{S}\funcr{P_m}E_m
	=\hat{V}^{\text{diff}}_\sigma\funcr{\tilde{\Psi}_m}f_m
	-\hat{S}\funcr{\tilde{\Psi}_m}U_m,
	\label{eq:adjoint_eq-block}
\end{equation}
with Hermitian $U_m$.
Projection onto the block fixes $U_m=V_{m m}f_m$, where
\begin{equation}
	V_{m' m}=\int\funcr{\tilde{\Psi}^\dagger_{m'}}
	\hat{V}^{\text{diff}}_\sigma\funcr{\tilde{\Psi}_m}\,\rd\vrr.
	\label{eq:v_eff-block}
\end{equation}
For the in-block adjoint component
$C_{m m}=\int\funcr{\tilde{\Psi}^\dagger_m}\hat{S}\funcr{P_m}\,\rd\vrr$,
the eigenvalue variation gives
\begin{equation}
	\frac{C_{m m}+C^\dagger_{m m}}{2}
	=\frac{1}{2}\left(V_{m m}-\eta I_{N_m}\right)\funcd{f_m}{\mu},
	\label{eq:adjoint_gauge-block}
\end{equation}
where $\funcd{f_m}{\mu}=-\funcd{f_m}{\varepsilon_{m\mathbf{k}\sigma}}$ and $\eta$ is determined by Eq.~\eqref{eq:chemical_multiplier}.
The anti-Hermitian part is set to zero.

The initial guess of Appendix~\ref{app:orbital_expansion} becomes
\begin{equation}
	\begin{aligned}
		\funcr{P^{(0)}_m} & =\sum_{m'}^{\mathrm{ret}}\funcr{\tilde{\Psi}_{m'}}C^{(0)}_{m' m}, \\
		C^{(0)}_{m' m}    & =\frac{V_{m' m}f_m}
		{\varepsilon_{m'\mathbf{k}\sigma}-\varepsilon_{m\mathbf{k}\sigma}},\qquad m'\ne m,
	\end{aligned}
\end{equation}
with the diagonal coefficient fixed by Eq.~\eqref{eq:adjoint_gauge-block}.
The potential gradients follow from the main-text expressions by replacing orbital sums within each block by traces; they are invariant under unitary rotations of equally occupied degenerate orbitals \cite{kzg-openshell}.

\subsection{Occupation constraints}
\label{app:occupation_constraints}
For fixed spin populations, each spin channel has its own Fermi level $\mu_\sigma$ and electron-number multiplier $\eta_\sigma$.
Equation~\eqref{eq:chemical_multiplier} then applies separately to each spin channel, with the sums restricted to $\alpha\in\sigma$, and $\eta$ is replaced by $\eta_\sigma$ in the corresponding adjoint equations.
At fixed Fermi level, $\eta=0$ but the occupation derivatives are retained.
For eigenvalue-independent occupations, these derivatives and the in-block adjoint components vanish.

\subsection{Symmetry of the difference operator}
\label{app:vdiff_symmetry}
Consider spatial symmetries of the KS problem that preserve $\mathbf{k}$ modulo a reciprocal lattice vector and leave the spin channel unchanged.
If the target and trial spin densities, their one-center matrices, and the weights share these symmetries, $\hat{V}^{\text{diff}}_\sigma$ is invariant under the same group.
Its matrix within a degenerate block therefore satisfies
\begin{equation}
	R_m^\dagger(g)V_{m m}R_m(g)=V_{m m},
\end{equation}
where $R_m(g)$ is the unitary symmetry representation in the $\hat{S}$-orthonormal KS basis.
For an irreducible block, Schur's lemma gives $V_{m m}=\nu_m I_{N_m}$ with real $\nu_m$, reducing the block equations to the band formulation.
This also holds for spin-polarized systems when the symmetry is preserved separately in each spin channel; symmetry of the total density alone is insufficient.
Repeated equivalent representations or symmetry-breaking residuals and weights can permit off-diagonal coupling, requiring the general block treatment.

\section{Regularization details}
\label{app:regularization}
In the core weight of Eq.~\eqref{eq:core_weight}, the square root extends the weight beyond the steeply decaying core density, and the second factor compensates for the radial volume element $r^2\,\rd r$ near the nucleus, with $r_0$ keeping the weight finite at $r=0$.

The tie penalty uses the target PS one-center density
\begin{equation}
	\tilde n^a_{\mathrm{t},\sigma}=\sum_{i_1i_2}D^a_{\mathrm{t},\sigma i_1i_2}\,
	\tilde{\phi}^a_{i_1}\tilde{\phi}^a_{i_2}+\frac{1}{N_s}\tilde{n}_c^a,
\end{equation}
where $N_s$ is the number of spin channels.

For the smooth-potential contribution to $\Delta E^a_\sigma$, $w^a_{\mathrm{t}}\tilde n^a_{\mathrm{t},\sigma}$ is expanded in real spherical harmonics and represented by localized functions on the smooth grid.
On that grid, the discrete divergence and gradient for $\mathcal{L}_{\mathrm{s}}$ use the same finite-difference stencil.
The regularization terms depend only on the potentials and fixed target quantities.
The corresponding additions to the gradients are
\begin{equation}
	\begin{aligned}
		\Delta g_{\tilde v,\sigma}   & =-2\lambda_{\mathrm{s}}\nabla^2\tilde v_{xc,\sigma}
		-2\lambda_{\mathrm{t}}\sum_a\Delta E^a_\sigma\,w^a_{\mathrm{t}}\tilde n^a_{\mathrm{t},\sigma}, \\
		\Delta g^a_{v,\sigma}        & =2\lambda_{\mathrm{b}}w^a_{\mathrm{b}}
		(v^a_{xc,\sigma}-\tilde v^a_{xc,\sigma})                                                       \\
		                             & \quad+2\lambda_{\mathrm{c}}w^a_{\mathrm{c}}
		(v^a_{xc,\sigma}-v^{a,\mathrm{ref}}_{xc,\sigma}),                                              \\
		\Delta g^a_{\tilde v,\sigma} & =-2\lambda_{\mathrm{b}}w^a_{\mathrm{b}}
		(v^a_{xc,\sigma}-\tilde v^a_{xc,\sigma})                                                       \\
		                             & \quad+2\lambda_{\mathrm{t}}\Delta E^a_\sigma\,
		w^a_{\mathrm{t}}\tilde n^a_{\mathrm{t},\sigma}.
	\end{aligned}
	\label{eq:regularization_gradients}
\end{equation}

%% file: si.tex
\renewcommand{\baselinestretch}{1}\selectfont
\raggedbottom
\section*{Supporting Information}
\setlength{\intextsep}{3pt}
\setcounter{figure}{0}
\setcounter{table}{0}
\setcounter{subsection}{0}
\setcounter{subsubsection}{0}
\renewcommand{\thefigure}{S\arabic{figure}}
\renewcommand{\thetable}{S\arabic{table}}
\renewcommand{\theHfigure}{si.\arabic{figure}}
\renewcommand{\theHtable}{si.\arabic{table}}
\renewcommand{\theHsubsection}{si.\arabic{subsection}}
\renewcommand{\theHsubsubsection}{\theHsubsection.\arabic{subsubsection}}

In periodic LDA comparisons, the cell-average potential is subtracted.
Density residuals are iKS minus target and are magnified as indicated in the legends.
PS profiles follow the main-text AE paths; atomic profiles follow selected directions $\hat R$ from each nucleus.
For Fe and O$_2$, spin-up and spin-down channels are shown on the left and right, respectively.

\newlength{\SIpanelwidth}
\setlength{\SIpanelwidth}{0.48235294\textwidth}
\newcommand{\SIplot}[5][\linewidth]{%
	\begin{minipage}[t]{#2}\centering\vspace{0pt}%
		\subfloat[#4]{\begin{minipage}[c][#3][c]{\linewidth}\centering
				\includegraphics[width=#1]{#5}%
			\end{minipage}}%
	\end{minipage}%
}

\subsection{Density errors and regularization}

\begin{table}[H]
	\caption{Decomposition of the dimensionless $L^1$ density error per valence electron, $\mathcal{E}_1$ [Eq.~\eqref{eq:l1_error}], into the PS contribution $\tilde{\mathcal{E}}_1$ and the sum of the atomic contributions $\sum_a\mathcal{E}^a_1$. All values are multiplied by $10^5$ and evaluated at the final checkpoints, with the PS term integrated on the fine grid after the final self-consistent KS solution.}
	\label{tab:si_density_errors}
	\centering
	\begin{minipage}{0.6\linewidth}
		\centering
		\begin{ruledtabular}
			\begin{tabular}{ccccc}
				System     & Target & \multicolumn{1}{c}{$\tilde{\mathcal{E}}_1$ (PS)} & \multicolumn{1}{c}{$\sum_a\mathcal{E}^a_1$ (atomic)} & \multicolumn{1}{c}{$\mathcal{E}_1$ (total)} \\
				\colrule
				Si         & LDA    & 0.29                                             & 0.69                                                 & 0.98                                        \\
				           & SCAN   & 2.13                                             & 1.55                                                 & 3.68                                        \\
				           & HSE06  & 2.46                                             & 3.16                                                 & 5.62                                        \\
				           & HF     & 10.13                                            & 14.11                                                & 24.24                                       \\
				\colrule
				LiF        & LDA    & 0.85                                             & 0.16                                                 & 1.01                                        \\
				           & SCAN   & 2.07                                             & 0.59                                                 & 2.66                                        \\
				           & HSE06  & 0.52                                             & 0.48                                                 & 1.00                                        \\
				           & HF     & 2.39                                             & 1.97                                                 & 4.36                                        \\
				\colrule
				MgO        & LDA    & 0.42                                             & 0.58                                                 & 1.00                                        \\
				           & SCAN   & 1.73                                             & 0.63                                                 & 2.36                                        \\
				           & HSE06  & 0.53                                             & 0.46                                                 & 0.99                                        \\
				           & HF     & 1.11                                             & 2.59                                                 & 3.70                                        \\
				\colrule
				Cu         & LDA    & 0.87                                             & 0.13                                                 & 1.00                                        \\
				           & SCAN   & 1.36                                             & 0.36                                                 & 1.71                                        \\
				           & HSE06  & 1.79                                             & 0.61                                                 & 2.40                                        \\
				           & HF     & 3.29                                             & 1.69                                                 & 4.98                                        \\
				\colrule
				Fe         & LDA    & 2.95                                             & 0.48                                                 & 3.42                                        \\
				           & SCAN   & 9.35                                             & 1.39                                                 & 10.73                                       \\
				           & HSE06  & 4.33                                             & 1.10                                                 & 5.43                                        \\
				           & HF     & 10.01                                            & 4.43                                                 & 14.44                                       \\
				\colrule
				C$_3$H$_8$ & LDA    & 0.66                                             & 0.32                                                 & 0.99                                        \\
				           & HF     & 2.76                                             & 1.21                                                 & 3.96                                        \\
				           & CCSD   & 3.19                                             & 0.73                                                 & 3.92                                        \\
				\colrule
				O$_2$      & LDA    & 0.78                                             & 0.22                                                 & 1.00                                        \\
				           & HF     & 2.77                                             & 1.44                                                 & 4.21                                        \\
				           & CCSD   & 3.25                                             & 1.72                                                 & 4.97                                        \\
			\end{tabular}
		\end{ruledtabular}
	\end{minipage}
\end{table}

\begin{table}[H]
	\caption{Minima of the mean-subtracted AE xc potentials along the periodic LDA comparison paths, in Ha. Differences are iKS@LDA minus LDA.}
	\label{tab:si_lda_core_wells}
	\centering
	\begin{ruledtabular}
		\begin{tabular}{l*{3}{d{3.2}}}
			System            & \multicolumn{1}{c}{LDA} & \multicolumn{1}{c}{iKS@LDA} & \multicolumn{1}{c}{Difference} \\
			\colrule
			Si                & -11.50                  & -11.41                      & 0.09                           \\
			LiF               & -7.23                   & -7.93                       & -0.70                          \\
			MgO               & -9.86                   & -10.10                      & -0.24                          \\
			Cu                & -25.99                  & -26.68                      & -0.69                          \\
			Fe ($\uparrow$)   & -22.97                  & -22.28                      & 0.69                           \\
			Fe ($\downarrow$) & -22.99                  & -21.93                      & 1.06                           \\
		\end{tabular}
	\end{ruledtabular}
\end{table}

\begin{table}[H]
	\caption{Final regularization strengths and penalties. $\lambda_\mathrm{s}$ is in units of $10^{-9}$ and $\lambda_\mathrm{b}=\lambda_\mathrm{c}=\lambda_\mathrm{t}$ in units of $10^{-6}$ (Sec.~\ref{sec:comp}). All penalties are in units of $10^{-9}$; the largest tie mismatch $\max_{a\sigma}\abs{\Delta E^a_\sigma}$ is in mHa. Strengths remain above their floors when an inversion stops before the schedule ends.}
	\label{tab:si_regularization}
	\centering
	\begin{ruledtabular}
		\begin{tabular}{llccccccc}
			System     & Target & $\lambda_\mathrm{s}$ & $\lambda_\mathrm{b,c,t}$ & $\mathcal{L}_\mathrm{s}$ & $\mathcal{L}_\mathrm{c}$ & $\mathcal{L}_\mathrm{b}$ & $\mathcal{L}_\mathrm{t}$ & $\max\abs{\Delta E^a_\sigma}$ \\
			\colrule
			Si         & LDA    & 1                    & 3.06                     & 2.64                     & 5.38                     & 43.9                     & 0.153                    & 5.01                          \\
			           & PBE    & 17.9                 & 21.5                     & 50.9                     & 19.8                     & 292                      & 0.86                     & 4.48                          \\
			           & SCAN   & 1                    & 1                        & 11.1                     & 8.53                     & 13.4                     & 0.0203                   & 3.19                          \\
			           & HSE06  & 1                    & 1                        & 3.13                     & 9.97                     & 21.8                     & 0.266                    & 11.5                          \\
			           & HF     & 1                    & 1                        & 4.95                     & 117                      & 175                      & 0.00152                  & 0.874                         \\
			\colrule
			LiF        & LDA    & 17.9                 & 21.5                     & 110                      & 26.7                     & 275                      & 8.59                     & 17.4                          \\
			           & SCAN   & 1                    & 1                        & 18.7                     & 6.54                     & 4.39                     & 0.739                    & 26                            \\
			           & HSE06  & 1                    & 1                        & 14.8                     & 9.19                     & 4.1                      & 1.64                     & 40.2                          \\
			           & HF     & 1                    & 1                        & 27.8                     & 17.5                     & 6.83                     & 2.35                     & 48                            \\
			\colrule
			MgO        & LDA    & 1                    & 3.22                     & 6.29                     & 0.557                    & 33.3                     & 0.494                    & 9.36                          \\
			           & SCAN   & 1                    & 1.49                     & 19                       & 1.99                     & 14.1                     & 3.57                     & 41.3                          \\
			           & HSE06  & 1                    & 6.27                     & 9.09                     & 10.5                     & 78.7                     & 10.4                     & 37.8                          \\
			           & HF     & 1                    & 2.76                     & 18.1                     & 27                       & 89                       & 23.7                     & 92.6                          \\
			\colrule
			Cu         & LDA    & 1                    & 1                        & 4.1                      & 0.209                    & 10.8                     & 0.766                    & 27.7                          \\
			           & PBE    & 1                    & 1                        & 4.31                     & 0.603                    & 15.8                     & 0.685                    & 26.2                          \\
			           & SCAN   & 1                    & 1                        & 5.73                     & 0.942                    & 13.3                     & 1.08                     & 32.9                          \\
			           & HSE06  & 1                    & 1                        & 7.63                     & 3.14                     & 11.9                     & 9.05                     & 95.1                          \\
			           & HF     & 1                    & 1                        & 17.7                     & 47.3                     & 34.8                     & 65.5                     & 256                           \\
			\colrule
			Fe         & LDA    & 10                   & 1                        & 55.8                     & 0.706                    & 24.6                     & 0.153                    & 11.4                          \\
			           & SCAN   & 10                   & 1                        & 78.9                     & 3.5                      & 25.4                     & 0.318                    & 17.8                          \\
			           & HSE06  & 10                   & 1                        & 43.8                     & 8.38                     & 46.7                     & 1.56                     & 37.4                          \\
			           & HF     & 10                   & 1                        & 92.4                     & 107                      & 171                      & 41.5                     & 171                           \\
			\colrule
			C$_3$H$_8$ & LDA    & 1                    & 9.94                     & 21.4                     & 11                       & 59                       & 0.718                    & 4.94                          \\
			           & HF     & 1                    & 1                        & 38.3                     & 2.85                     & 13.4                     & 2.99                     & 32                            \\
			           & CCSD   & 1                    & 1                        & 31                       & 1.91                     & 3.71                     & 1.71                     & 23.9                          \\
			\colrule
			O$_2$      & LDA    & 1                    & 3.39                     & 31.1                     & 4.87                     & 19.4                     & 1.61                     & 11.7                          \\
			           & HF     & 1                    & 1                        & 48.6                     & 14.6                     & 20.8                     & 14.1                     & 60.7                          \\
			           & CCSD   & 1                    & 1                        & 53.1                     & 24.2                     & 51.8                     & 0.17                     & 9.21                          \\
		\end{tabular}
	\end{ruledtabular}
\end{table}

\subsection{Convergence}

\begin{table}[H]
	\caption{Occupation-width test for the inversion of the HF density of Si (target width 0.10~eV). $N_{\mathrm{CB}}$ is the Brillouin-zone-weighted population above the four valence bands, in electrons per primitive cell; $\mathcal{E}_1$ is the final optimization-history error. Optimizer and regularization settings are identical, and all runs stop on stagnation.}
	\label{tab:si_si_smearing}
	\centering
	\begin{ruledtabular}
		\begin{tabular}{ccccc}
			Width (eV) & $N_{\mathrm{CB}}$   & $\mathcal{E}_1$     & Local gap (eV) & Iterations \\
			\colrule
			0.10       & $7.21\times10^{-6}$ & $2.42\times10^{-4}$ & 1.551          & 5935       \\
			0.05       & $1.43\times10^{-9}$ & $2.51\times10^{-4}$ & 1.548          & 5787       \\
			0.01       & $<10^{-40}$         & $2.49\times10^{-4}$ & 1.548          & 5318       \\
		\end{tabular}
	\end{ruledtabular}
\end{table}

\begin{table}[H]
	\caption{Number of L-BFGS iterations and stopping condition (Sec.~\ref{sec:imp}) of each inversion.}
	\label{tab:si_iterations}
	\centering
	\begin{ruledtabular}
		\begin{tabular}{llrl}
			System     & Target & \multicolumn{1}{c}{Iterations} & Stopping condition  \\
			\colrule
			Si         & LDA    & 3400                           & Convergence         \\
			           & SCAN   & 5359                           & Stagnation          \\
			           & HSE06  & 5198                           & Stagnation          \\
			           & HF     & 5935                           & Stagnation          \\
			\colrule
			LiF        & LDA    & 1510                           & Convergence         \\
			           & SCAN   & 5823                           & Stagnation          \\
			           & HSE06  & 6192                           & Convergence         \\
			           & HF     & 5363                           & Stagnation          \\
			\colrule
			MgO        & LDA    & 3384                           & Convergence         \\
			           & SCAN   & 4108                           & Line-search failure \\
			           & HSE06  & 2720                           & Convergence         \\
			           & HF     & 3519                           & Line-search failure \\
			\colrule
			Cu         & LDA    & 4568                           & Convergence         \\
			           & SCAN   & 4999                           & Stagnation          \\
			           & HSE06  & 5009                           & Stagnation          \\
			           & HF     & 5725                           & Stagnation          \\
			\colrule
			Fe         & LDA    & 4999                           & Stagnation          \\
			           & SCAN   & 4999                           & Stagnation          \\
			           & HSE06  & 5697                           & Stagnation          \\
			           & HF     & 5488                           & Stagnation          \\
			\colrule
			C$_3$H$_8$ & LDA    & 2260                           & Convergence         \\
			           & HF     & 4999                           & Stagnation          \\
			           & CCSD   & 5133                           & Stagnation          \\
			\colrule
			O$_2$      & LDA    & 3325                           & Convergence         \\
			           & HF     & 5586                           & Stagnation          \\
			           & CCSD   & 5650 + 2032\textsuperscript{1} & Stagnation          \\
		\end{tabular}
	\end{ruledtabular}
	\par\smallskip
	{\footnotesize\noindent\textsuperscript{1}Original run and continuation (restarted) after the wall-time limit.\par}
\end{table}

\begin{figure}[H]
	\centering
	\SIplot{\SIpanelwidth}{2.351642in}{Si}{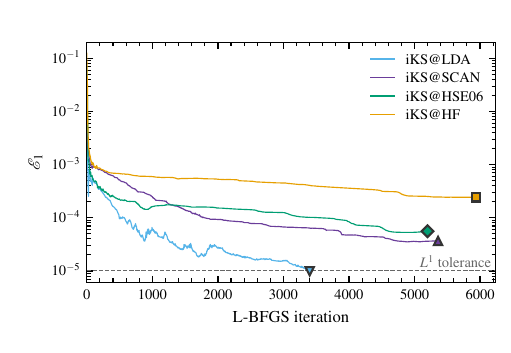}
	\hfill
	\SIplot{\SIpanelwidth}{2.351642in}{MgO}{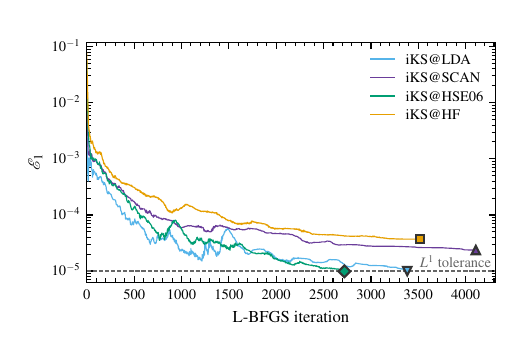}\par\medskip
	\SIplot{\SIpanelwidth}{2.351642in}{Fe}{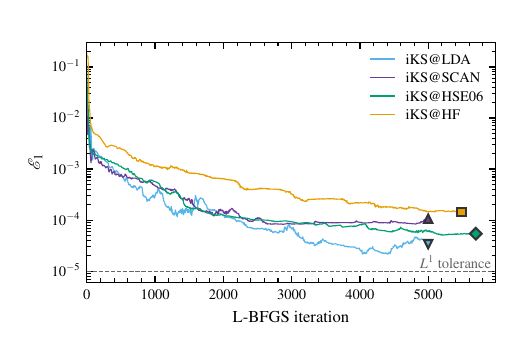}
	\hfill
	\SIplot{\SIpanelwidth}{2.351642in}{O$_2$}{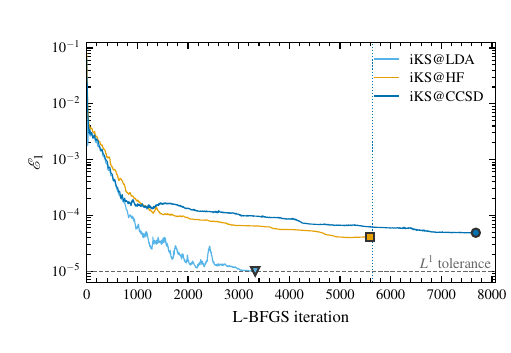}\par
	\caption{$L^1$ density error per valence electron, $\mathcal{E}_1$ [Eq.~\eqref{eq:l1_error}], as recorded during the optimization of (a) Si, (b) MgO, (c) Fe, and (d) O$_2$. The markers show the final iterates, the dashed line the convergence tolerance, and the dotted line in (d) the start of the continuation of the CCSD inversion.}
	\label{fig:si_l1_history}
\end{figure}

\clearpage
\subsection{Si: SCAN and \texorpdfstring{r$^2$SCAN}{r2SCAN} inversions at 400 eV}
\label{sec:si_si_cutoff}
\begin{figure}[H]
	\centering
	\includegraphics[width=\textwidth]{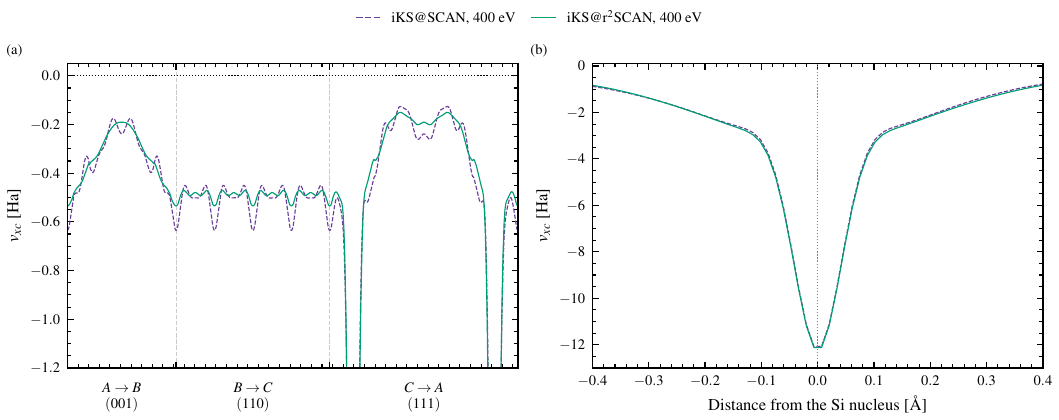}
	\caption{Si AE xc potentials from inversion of the SCAN (dashed purple) and r$^2$SCAN (green) targets at 400~eV. (a)~The periodic path used in the main text, with the core wells clipped. (b)~A zoom around the first Si nucleus on the $C\to A$ segment. Potentials retain their stored references.}
	\label{fig:si_si_cutoff}
\end{figure}

We compare SCAN and r$^2$SCAN inversions of Si at a plane-wave cutoff of 400~eV, using the same remaining inversion settings.
Table~\ref{tab:si_si_cutoff} lists the final density errors; both runs stop on L-BFGS stagnation.
The corresponding AE xc potentials are shown in Fig.~\ref{fig:si_si_cutoff}.

\begin{table}[H]
	\caption{Si: final $L^1$ density error per valence electron for SCAN and r$^2$SCAN targets. Definitions are the same as Table~\ref{tab:si_density_errors}. All three error columns are multiplied by $10^5$.}
	\label{tab:si_si_cutoff}
	\centering
	\begin{ruledtabular}
		\begin{tabular}{lrrrrr}
			Target & Cutoff (eV) & PS & Atomic & Total & Iterations \\
			\colrule
			SCAN & 400 & 1.90 & 1.27 & 3.16 & 6864 \\
			r$^2$SCAN & 400 & 1.59 & 1.37 & 2.96 & 5705 \\
		\end{tabular}
	\end{ruledtabular}
\end{table}

\clearpage

\subsection{Tie mismatch of semilocal potentials}
\label{sec:si_tie}
The weights and target one-center densities used in Table~\ref{tab:si_tie_mismatch} are defined in Appendix~\ref{app:regularization}.

\begin{table}[H]
	\caption{Tie mismatch $\Delta E^a_\sigma$ [Eq.~\eqref{eq:tie_mismatch}] for LDA and PBE potentials evaluated on the LDA target densities, in mHa. The one-center and smooth-grid columns give the weighted potential-energy contributions. The two O atoms are equivalent.}
	\label{tab:si_tie_mismatch}
	\centering
	\begin{ruledtabular}
		\begin{tabular}{lll*{3}{d{4.3}}}
			System & Potential & Atom           & \multicolumn{1}{c}{One-center} & \multicolumn{1}{c}{Smooth grid} & \multicolumn{1}{c}{$\Delta E^a_\sigma$} \\
			\colrule
			Cu     & LDA       & Cu             & -408.882                       & -409.054                        & 0.173                                   \\
			       & PBE       & Cu             & -414.579                       & -413.913                        & -0.666                                  \\
			\colrule
			MgO    & LDA       & Mg             & -180.656                       & -180.861                        & 0.205                                   \\
			       & LDA       & O              & -951.683                       & -951.551                        & -0.132                                  \\
			       & PBE       & Mg             & -185.686                       & -185.565                        & -0.122                                  \\
			       & PBE       & O              & -968.109                       & -966.631                        & -1.478                                  \\
			\colrule
			O$_2$  & LDA       & O $\uparrow$   & -572.171                       & -572.084                        & -0.087                                  \\
			       & LDA       & O $\downarrow$ & -386.640                       & -386.689                        & 0.048                                   \\
			       & PBE       & O $\uparrow$   & -581.407                       & -580.807                        & -0.600                                  \\
			       & PBE       & O $\downarrow$ & -395.208                       & -394.955                        & -0.253                                  \\
		\end{tabular}
	\end{ruledtabular}
\end{table}

\subsection{Inversion without regularization}
\label{sec:si_noreg}
To assess the effect of regularization, we repeat the LDA inversions of Si, LiF, MgO, Cu, Fe, O$_2$, and C$_3$H$_8$, the PBE inversions of Si and Cu, and the HF inversions of Si, LiF, MgO, Cu, and Fe with all four penalties disabled, retaining the weights, initial potentials, and optimizer settings.
Without regularization, the LDA and PBE inversions reach the $10^{-5}$ stopping tolerance in 90--2490 iterations, whereas the corresponding regularized runs take 1510--4999 iterations (Table~\ref{tab:si_noreg_density}).
The regularized PBE inversion for Cu and LDA inversion for Fe instead stop on stagnation, at final errors of $1.6\times10^{-5}$ and $3.4\times10^{-5}$, respectively.
All five unregularized HF inversions stagnate.
Their final density errors are lower than the regularized results by factors of 1.8--6.0 for Si, LiF, MgO, and Cu, but higher for Fe ($2.9\times10^{-4}$ versus $1.4\times10^{-4}$).

\begin{table}[H]
	\caption{Inversions without regularization: iteration count, stopping condition (convergence or stagnation), and final $L^1$ density error per valence electron [Eq.~\eqref{eq:l1_error}], split into PS and atomic contributions. Errors are in units of $10^{-6}$; the last column gives the regularized result. The stopping condition uses the optimization-history error, while the tabulated PS errors are evaluated on the fine grid after the final KS solution.}
	\label{tab:si_noreg_density}
	\centering
	\begin{ruledtabular}
		\begin{tabular}{llrcrrrr}
			System & Target & Iterations & Stop  & PS    & Atomic & Total & Total (reg.) \\
			\colrule
			Si     & LDA    & 540        & conv. & 5.5   & 4.3    & 9.9   & 9.8          \\
			Si     & PBE    & 1177       & conv. & 3.6   & 6.1    & 9.8   & 9.5          \\
			Si     & HF     & 4492       & stag. & 5.7   & 34.8   & 40.4  & 242.4        \\
			LiF    & LDA    & 119        & conv. & 8.7   & 0.6    & 9.3   & 10.1         \\
			LiF    & HF     & 4438       & stag. & 8.8   & 5.4    & 14.2  & 43.6         \\
			MgO    & LDA    & 90         & conv. & 5.9   & 3.5    & 9.4   & 10.0         \\
			MgO    & HF     & 4696       & stag. & 9.5   & 10.1   & 19.6  & 37.0         \\
			Cu     & LDA    & 171        & conv. & 7.5   & 1.7    & 9.2   & 10.0         \\
			Cu     & PBE    & 1225       & conv. & 8.0   & 1.9    & 9.9   & 15.6         \\
			Cu     & HF     & 4128       & stag. & 17.5  & 10.4   & 27.9  & 49.8         \\
			Fe     & LDA    & 670        & conv. & 7.1   & 2.1    & 9.2   & 34.2         \\
			Fe     & HF     & 4556       & stag. & 251.3 & 41.0   & 292.3 & 144.4        \\
			O$_2$  & LDA    & 2490       & conv. & 7.7   & 2.3    & 10.0  & 10.0         \\
			C$_3$H$_8$ & LDA & 2068      & conv. & 8.3   & 1.6    & 9.9   & 9.9          \\
		\end{tabular}
	\end{ruledtabular}
\end{table}

For a direct comparison of potential shapes, Table~\ref{tab:si_noreg_mismatch} evaluates the penalties of both final potentials at the same nonzero strengths.
Without regularization, the core penalty increases by factors of about 5--3100, with the largest increase for the HF target of Cu.
The boundary penalty increases in thirteen of the fourteen cases, whereas the tie penalty decreases in eleven.
Regularization therefore does not uniformly reduce the final tie mismatch, even when it suppresses large deviations of the core potential.

\begin{table}[H]
	\caption{Penalty terms and largest tie mismatch of the final potentials with (reg.) and without (no reg.) regularization. For comparison, both rows of each pair are evaluated at the final strengths of the regularized run (Table~\ref{tab:si_regularization}); all four penalties were disabled during the unregularized optimization. Penalties are in units of $10^{-9}$ and $\max_{a\sigma}\abs{\Delta E^a_\sigma}$ is in mHa.}
	\label{tab:si_noreg_mismatch}
	\centering
	\begin{ruledtabular}
		\begin{tabular}{lllrrrrr}
			System & Target & Run     & $\mathcal{L}_\mathrm{s}$ & $\mathcal{L}_\mathrm{c}$ & $\mathcal{L}_\mathrm{b}$ & $\mathcal{L}_\mathrm{t}$ & $\max\abs{\Delta E^a_\sigma}$ \\
			\colrule
			Si     & LDA    & reg.    & 2.64                     & 5.38                     & 43.9                     & 0.153                    & 5.01                          \\
			       &        & no reg. & 2.27                     & 26.3                     & 71.3                     & 0.057                    & 3.05                          \\
			\colrule
			Si     & PBE    & reg.    & 50.9                     & 19.8                     & 292                      & 0.86                     & 4.48                          \\
			       &        & no reg. & 50                       & 2400                     & 527                      & 0.19                     & 2.11                          \\
			\colrule
			Si     & HF     & reg.    & 4.95                     & 117                      & 175                      & 0.00152                  & 0.874                         \\
			       &        & no reg. & 5.36                     & 3270                     & 1010                     & 0.0139                   & 2.63                          \\
			\colrule
			LiF    & LDA    & reg.    & 110                      & 26.7                     & 275                      & 8.59                     & 17.4                          \\
			       &        & no reg. & 145                      & 430                      & 91.4                     & 3.05                     & 11.9                          \\
			\colrule
			LiF    & HF     & reg.    & 27.8                     & 17.5                     & 6.83                     & 2.35                     & 48                            \\
			       &        & no reg. & 31.7                     & 730                      & 551                      & 17.7                     & 107                           \\
			\colrule
			MgO    & LDA    & reg.    & 6.29                     & 0.557                    & 33.3                     & 0.494                    & 9.36                          \\
			       &        & no reg. & 5.74                     & 53.9                     & 63.8                     & 0.463                    & 12                            \\
			\colrule
			MgO    & HF     & reg.    & 18.1                     & 27                       & 89                       & 23.7                     & 92.6                          \\
			       &        & no reg. & 18.6                     & $1.48\times10^{4}$       & 2660                     & 16.4                     & 62.9                          \\
			\colrule
			Cu     & LDA    & reg.    & 4.1                      & 0.209                    & 10.8                     & 0.766                    & 27.7                          \\
			       &        & no reg. & 1.31                     & 5.19                     & 44.5                     & 0.00179                  & 1.34                          \\
			\colrule
			Cu     & PBE    & reg.    & 4.31                     & 0.603                    & 15.8                     & 0.685                    & 26.2                          \\
			       &        & no reg. & 1.88                     & 37.1                     & 42.7                     & 0.0116                   & 3.4                           \\
			\colrule
			Cu     & HF     & reg.    & 17.7                     & 47.3                     & 34.8                     & 65.5                     & 256                           \\
			       &        & no reg. & 19.4                     & $1.46\times10^{5}$       & 365                      & 9.09                     & 95.3                          \\
			\colrule
			Fe     & LDA    & reg.    & 55.8                     & 0.706                    & 24.6                     & 0.153                    & 11.4                          \\
			       &        & no reg. & 20.7                     & 18.7                     & 81.5                     & 0.00532                  & 1.96                          \\
			\colrule
			Fe     & HF     & reg.    & 92.4                     & 107                      & 171                      & 41.5                     & 171                           \\
			       &        & no reg. & 114                      & $1.02\times10^{5}$       & 361                      & 6.77                     & 76.2                          \\
			\colrule
			O$_2$  & LDA    & reg.    & 31.1                     & 4.87                     & 19.4                     & 1.61                     & 11.7                          \\
			       &        & no reg. & 29.6                     & 722                      & 40.2                     & 4.17                     & 19.4                          \\
			\colrule
			C$_3$H$_8$ & LDA & reg.   & 21.4                     & 11.0                     & 59.0                     & 0.718                    & 4.94                          \\
			       &        & no reg. & 29.6                     & 380                      & 227                      & 0.325                    & 3.39                          \\
		\end{tabular}
	\end{ruledtabular}
\end{table}

\begin{figure}[H]
	\centering
	\includegraphics[width=\textwidth]{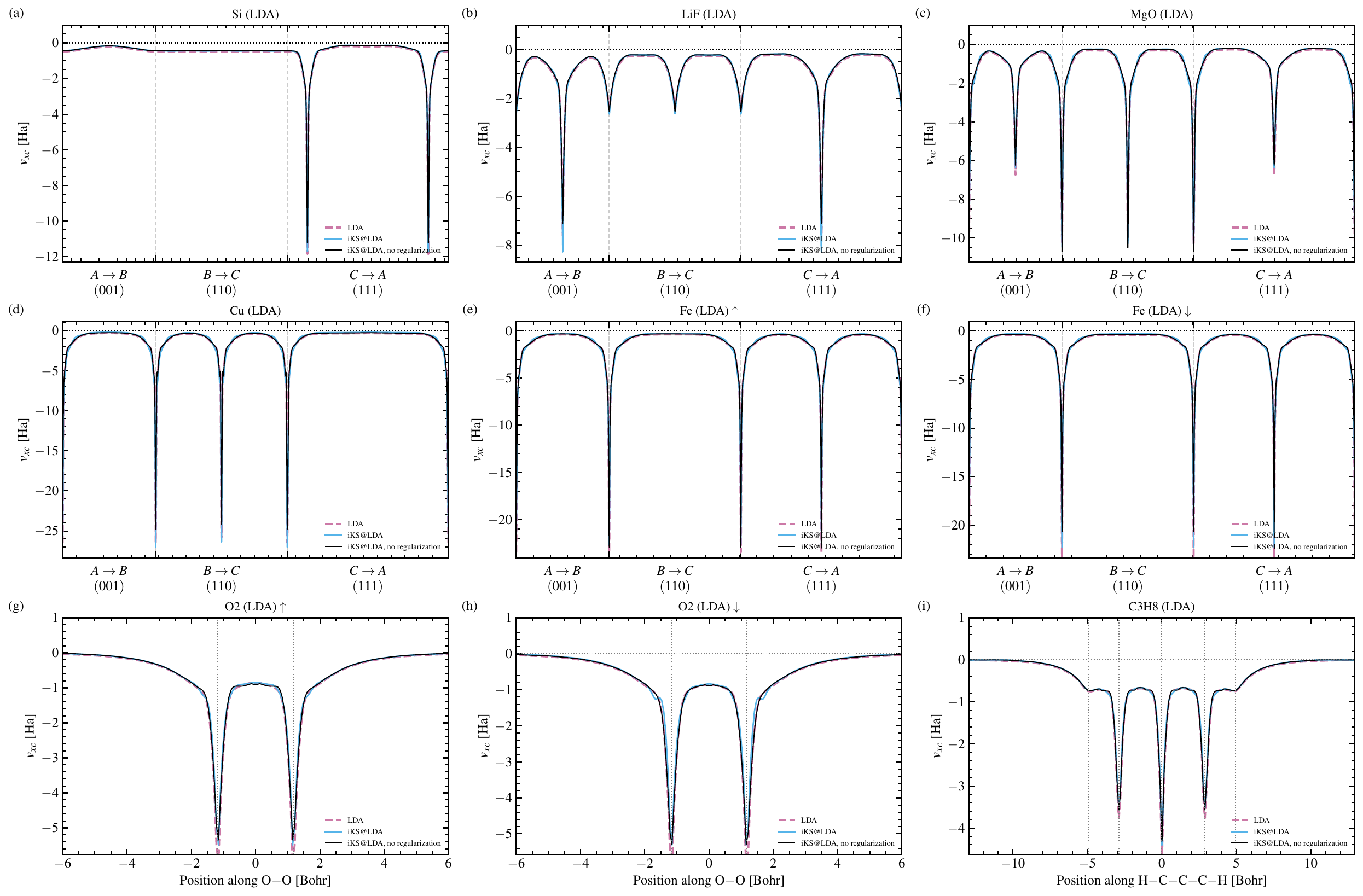}
	\caption{AE xc potentials with (blue) and without (black) regularization for the LDA targets: (a) Si, (b) LiF, (c) MgO, (d) Cu, (e,f) Fe spin up and down, (g,h) O$_2$ spin up and down, and (i) propane. Dashed curves show the LDA references. Periodic profiles follow the $A$--$B$--$C$--$A$ path defined in the main text; the O$_2$ profiles follow the O--O axis and the propane profile follows the H--C--C--C--H path of Fig.~\ref{fig:si_propane}(a).}
	\label{fig:si_noreg_ae_lda}
\end{figure}

\begin{figure}[H]
	\centering
	\includegraphics[width=\textwidth]{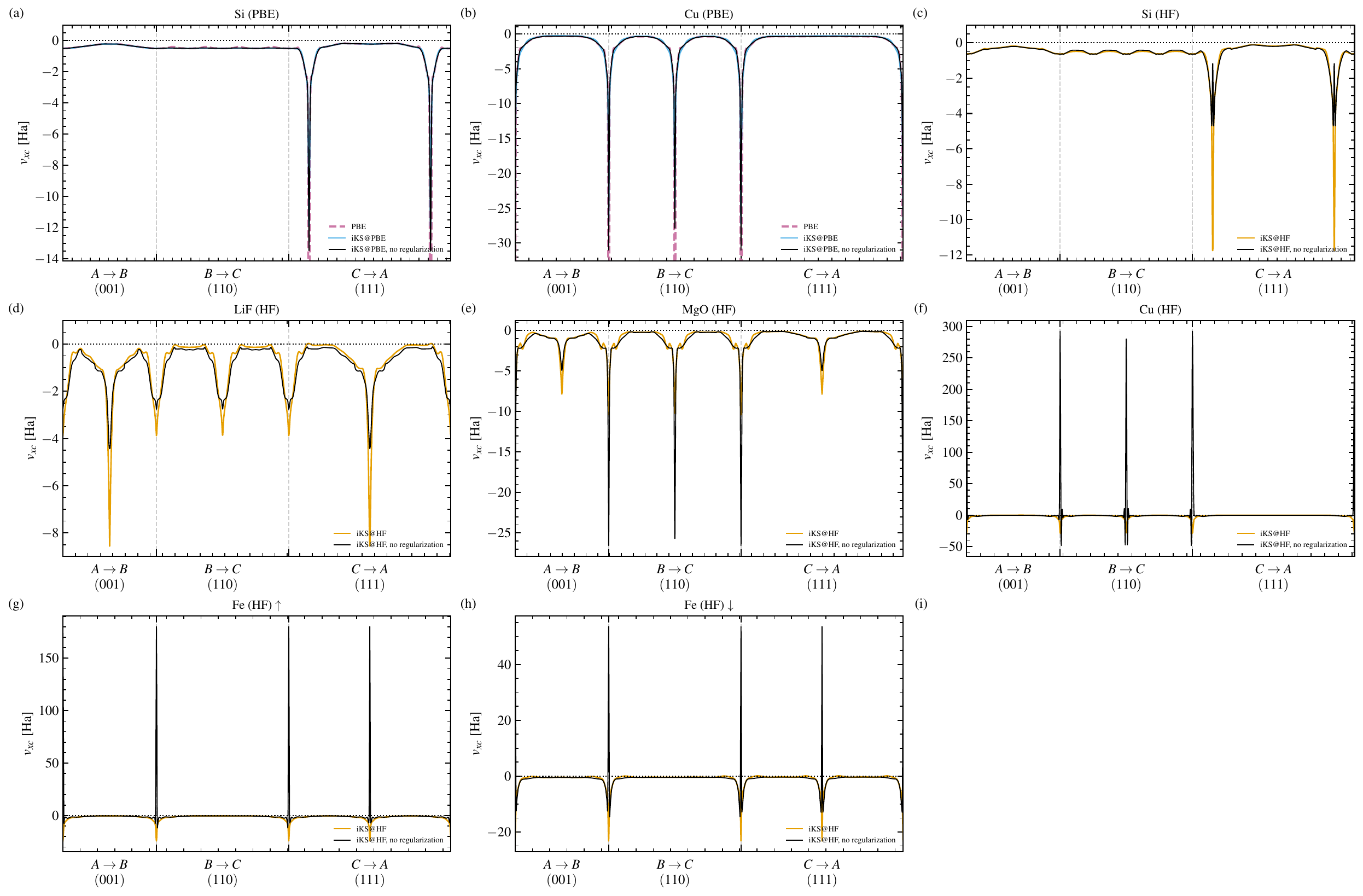}
	\caption{AE xc potentials with (colored) and without (black) regularization for the PBE targets of (a) Si and (b) Cu, and the HF targets of (c) Si, (d) LiF, (e) MgO, (f) Cu, and (g,h) Fe spin up and down. All profiles follow the same path as in Fig.~\ref{fig:si_noreg_ae_lda}. Dashed curves in (a,b) show the PBE references; their near-nuclear features extend beyond the displayed ranges, which are set by the iKS curves.}
	\label{fig:si_noreg_ae_pbehf}
\end{figure}

The LDA potentials broadly retain their shapes without regularization [Fig.~\ref{fig:si_noreg_ae_lda}], although the core-well depths change; for Cu, the minimum along the path is $-24.8$ rather than $-27.1$~Ha.
For the PBE targets, both inversions follow the reference away from the nuclei, but neither reproduces its sharp near-nuclear structure [Fig.~\ref{fig:si_noreg_ae_pbehf}(a,b)].
The HF potentials are more sensitive to regularization [Fig.~\ref{fig:si_noreg_ae_pbehf}(c--h)].
Without it, the minima along the path become shallower for Si and LiF ($-4.7$ versus $-11.8$~Ha and $-4.4$ versus $-8.6$~Ha), but deeper for MgO ($-26.6$ versus $-10.4$~Ha).
Cu and Fe develop positive spikes near the nuclei, reaching $+292$~Ha for Cu and $+180$ and $+54$~Ha for the two Fe spin channels; the regularized HF potentials remain below $+0.1$~Ha along these paths.

\begin{figure}[H]
	\centering
	\includegraphics[width=0.655\textwidth]{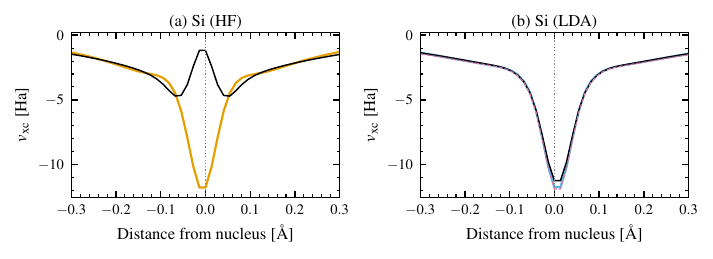}
	\caption{Enlarged AE xc potentials near a Si nucleus for the (a) HF and (b) LDA targets. Colored and black curves show the regularized and unregularized inversions, respectively; the dashed curve in (b) is the LDA reference. The vertical dotted lines mark the nucleus. The samples and colors are the same as in Figs.~\ref{fig:si_noreg_ae_lda} and~\ref{fig:si_noreg_ae_pbehf}.}
	\label{fig:si_noreg}
\end{figure}

The enlarged Si profiles in Fig.~\ref{fig:si_noreg} show how a small density error can coexist with a substantial change in the core potential.
For the HF target of Si, the unregularized potential has a nuclear maximum near $-1.2$~Ha between wells near $-4.7$~Ha, whereas the regularized potential has a nuclear minimum near $-11.8$~Ha.
For the LDA target of Si, the unregularized minimum is about $0.6$~Ha shallower than the reference, compared with $0.1$~Ha with regularization.
These results illustrate the weak density constraint on the potential near the nuclei.

\medskip

\begin{figure}[H]
	\centering
	\includegraphics[width=\textwidth]{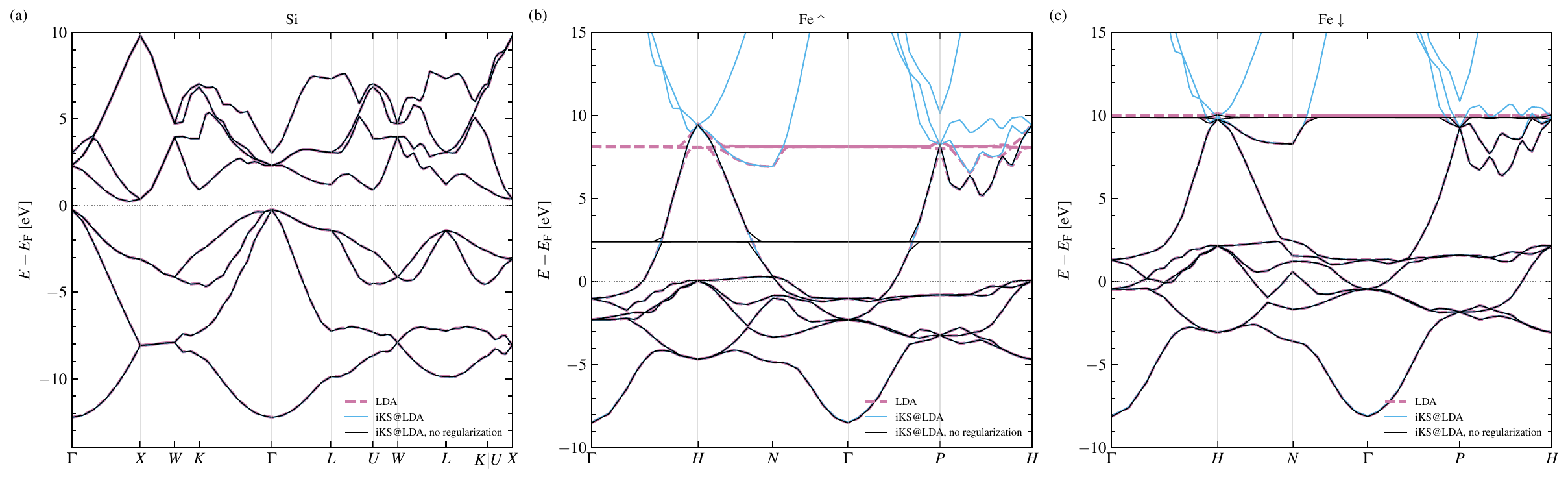}
	\caption{Band structures of the LDA targets (dashed) and the iKS potentials with (blue) and without (black) regularization for (a) Si and (b,c) Fe spin up and down. Bands are interpolated from the $12\times12\times12$ meshes; each calculation is aligned to its own Fermi level.}
	\label{fig:si_noreg_bands}
\end{figure}

\begin{figure}[H]
	\centering
	\includegraphics[width=0.666667\textwidth]{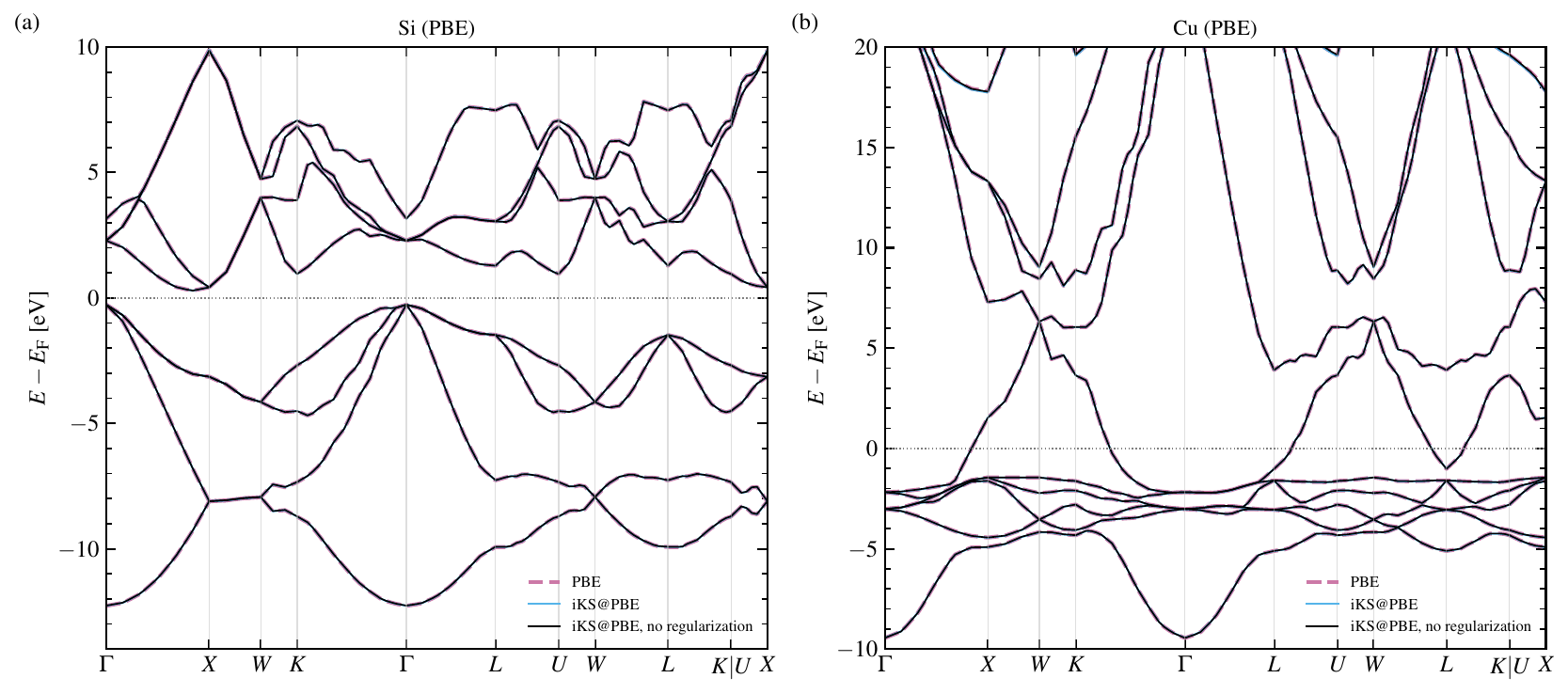}
	\caption{Band structures for the PBE targets of (a) Si and (b) Cu, with the same conventions and panel scale as Fig.~\ref{fig:si_noreg_bands}.}
	\label{fig:si_noreg_bands_pbe}
\end{figure}

\clearpage
The LDA band structures of Si, LiF, MgO, and Cu are closely reproduced with and without regularization; Fig.~\ref{fig:si_noreg_bands}(a) shows Si.
The gap errors without (with) regularization are $+0.004$ ($+0.004$), $+0.014$ ($-0.064$), and $+0.013$ ($+0.002$)~eV for Si, LiF, and MgO, respectively.
The PBE bands of Si and Cu are also closely reproduced (Fig.~\ref{fig:si_noreg_bands_pbe}); the Si gap errors are $-0.005$ and $-0.004$~eV without and with regularization.

Fe requires care because the default LDA setup produces nearly dispersionless levels in the target band structure (Fig.~\ref{fig:si_fe_gen2} and its discussion).
Without regularization, the spin-up iKS bands contain a nearly flat level at $+2.41$~eV, with a width of about $1.2$~meV along the path [Fig.~\ref{fig:si_noreg_bands}(b)].
The spin-down level lies at $9.9$--$10.1$~eV, close to the target level [Fig.~\ref{fig:si_noreg_bands}(c)].
Neither feature appears in the regularized bands shown here, whose widths along the path exceed $2$~eV.

\medskip

\clearpage

\subsection{Periodic systems}

\subsubsection{Si}
\begin{figure}[H]
	\centering
	\includegraphics[width=\textwidth]{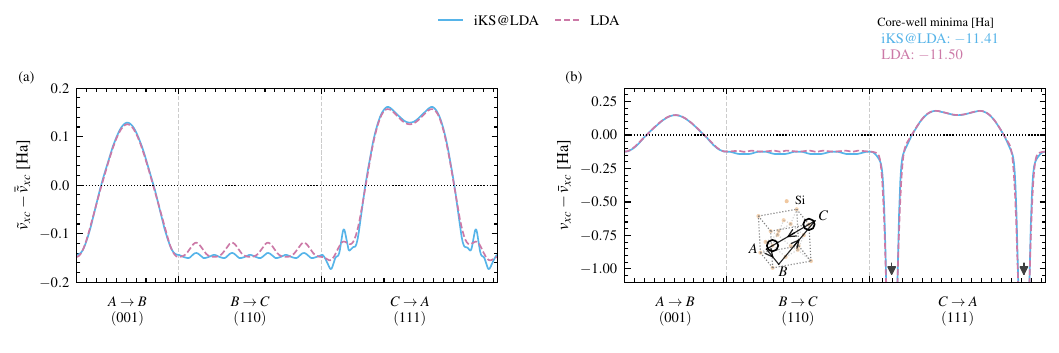}\par\medskip
	\setcounter{subfigure}{2}
	\SIplot{\SIpanelwidth}{2.351642in}{PS xc potential}{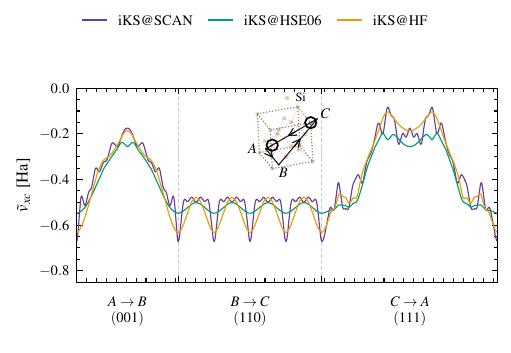}
	\hfill
	\SIplot{\SIpanelwidth}{2.351642in}{PS density}{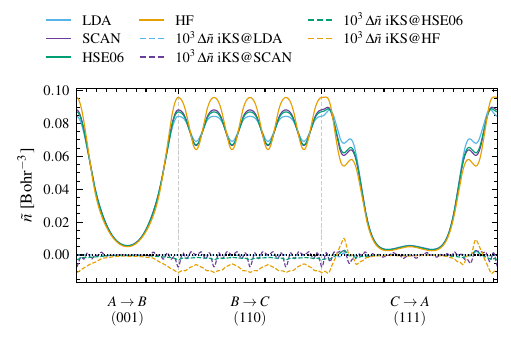}\par\medskip
	\SIplot[2.10in]{\SIpanelwidth}{3.15in}{Atomic density matrices}{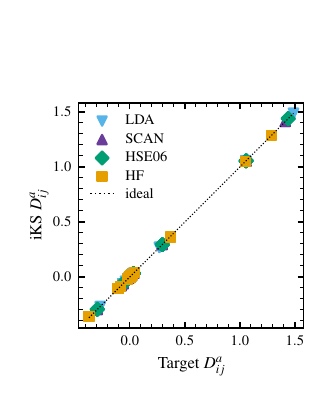}
	\hfill
	\SIplot{\SIpanelwidth}{3.15in}{Si atomic xc potentials}{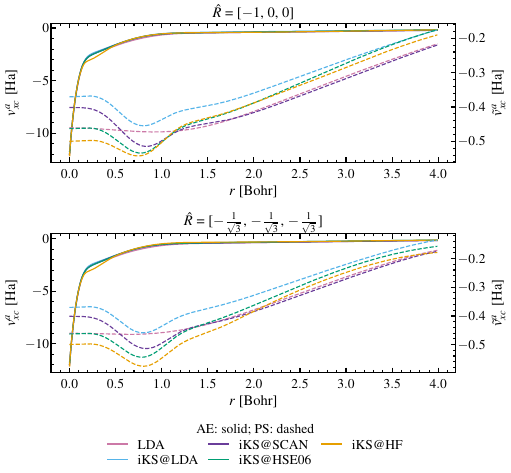}\par
	\caption{Si: (a) PS and (b) AE xc potentials of iKS@LDA compared with the LDA potential, (c) PS xc potentials, (d) PS densities and residuals ($\times10^3$), (e) atomic density matrices, and (f) atomic xc potentials.}
	\label{fig:si_si}
\end{figure}
\clearpage

\subsubsection{LiF}
\begin{figure}[H]
	\centering
	\includegraphics[width=\textwidth]{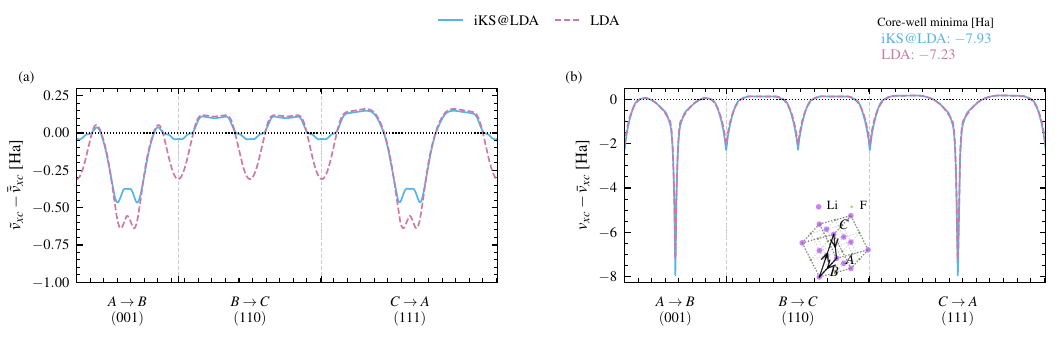}\par\medskip
	\setcounter{subfigure}{2}
	\SIplot{\SIpanelwidth}{2.351642in}{PS xc potential}{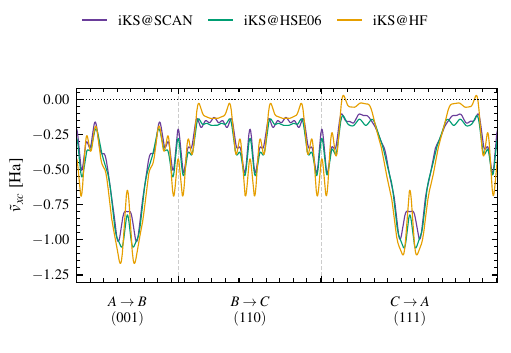}
	\hfill
	\SIplot{\SIpanelwidth}{2.351642in}{PS density}{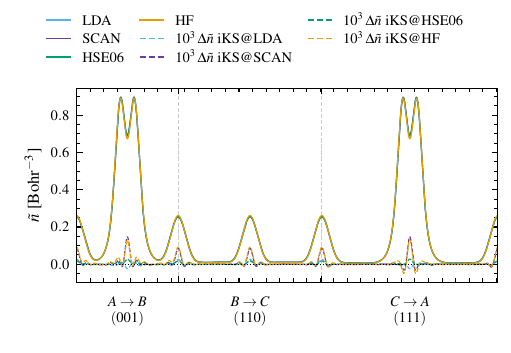}\par
	\SIplot[2.10in]{\SIpanelwidth}{2.70in}{Atomic density matrices}{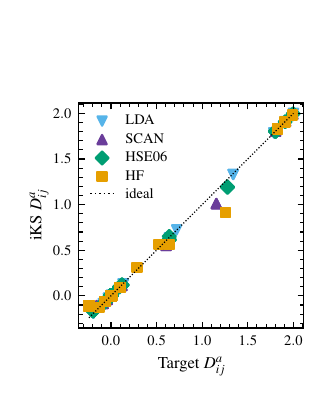}\par
	\caption{LiF: (a) PS and (b) AE xc potentials of iKS@LDA compared with the LDA potential, (c) PS xc potentials, (d) PS densities and residuals ($\times10^3$), and (e) atomic density matrices. Atomic xc potentials are shown in the continuation.}
	\label{fig:si_lif}
\end{figure}
\clearpage
\begin{figure}[H]
	\ContinuedFloat
	\renewcommand{\theHfigure}{si.cont.\arabic{figure}}
	\centering
	\setcounter{subfigure}{5}
	\SIplot{\SIpanelwidth}{3.15in}{Li atomic xc potentials}{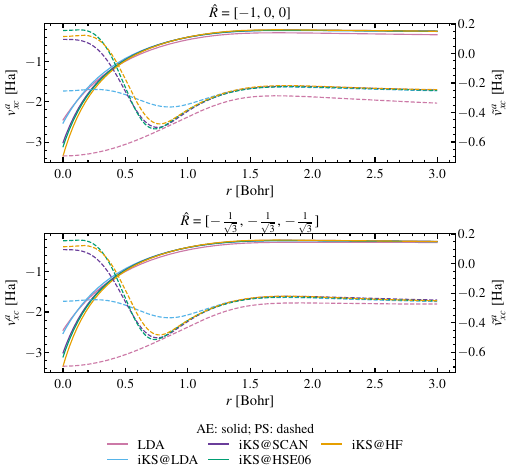}
	\hfill
	\SIplot{\SIpanelwidth}{3.15in}{F atomic xc potentials}{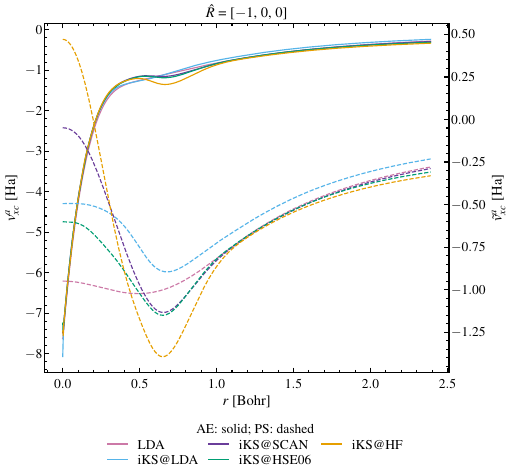}\par
	\caption{\textit{Continued.} LiF: (f,\,g) atomic xc potentials of Li and F.}
\end{figure}

\subsubsection{MgO}
\begin{figure}[H]
	\centering
	\includegraphics[width=\textwidth]{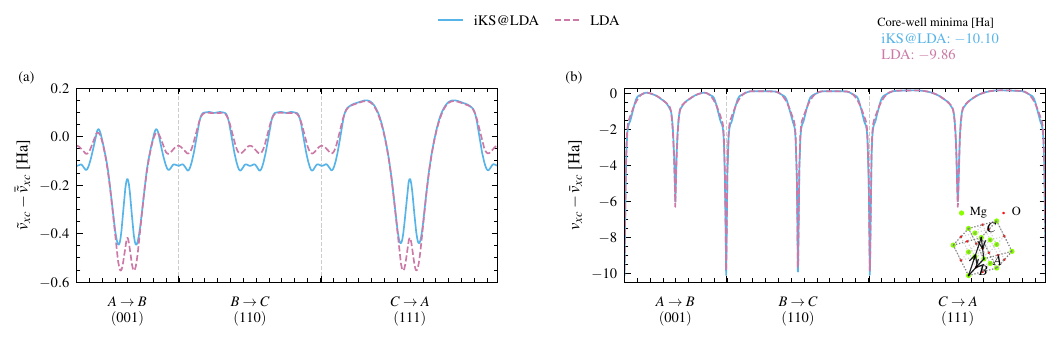}\par\medskip
	\caption{MgO: (a) PS and (b) AE xc potentials of iKS@LDA compared with the LDA potential. The remaining components are shown in the continuation.}
	\label{fig:si_mgo}
\end{figure}
\clearpage
\begin{figure}[H]
	\ContinuedFloat
	\renewcommand{\theHfigure}{si.cont.\arabic{figure}}
	\centering
	\setcounter{subfigure}{2}
	\SIplot{\SIpanelwidth}{2.351642in}{PS xc potential}{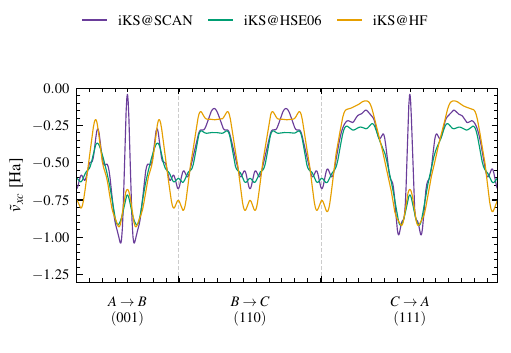}
	\hfill
	\SIplot{\SIpanelwidth}{2.351642in}{PS density}{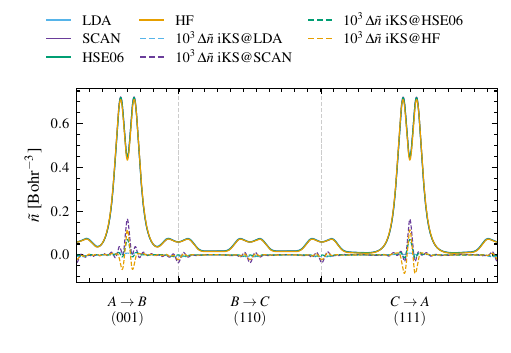}\par
	\SIplot[2.10in]{\SIpanelwidth}{2.70in}{Atomic density matrices}{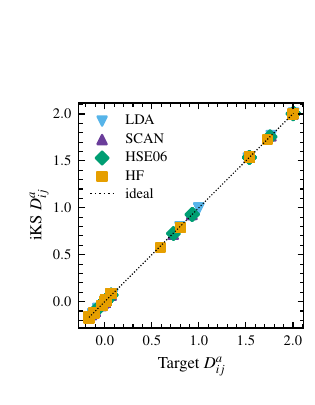}\par\medskip
	\SIplot{\SIpanelwidth}{3.15in}{Mg atomic xc potentials}{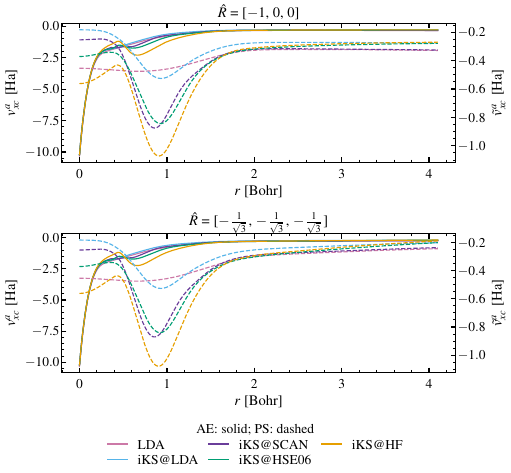}
	\hfill
	\SIplot{\SIpanelwidth}{3.15in}{O atomic xc potentials}{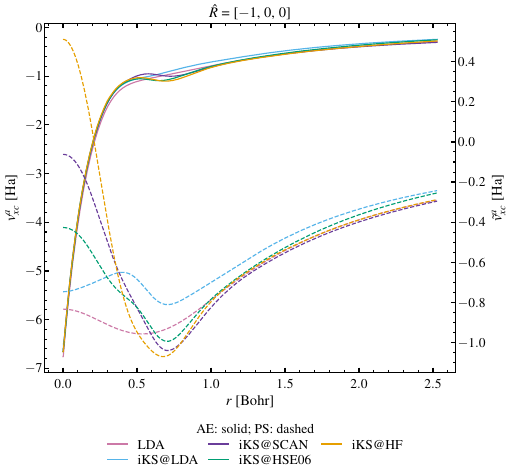}\par
	\caption{\textit{Continued.} MgO: (c) PS xc potentials, (d) PS densities and residuals ($\times10^3$), (e) atomic density matrices, and (f,\,g) atomic xc potentials of Mg and O.}
\end{figure}
\clearpage

\begin{figure}[H]
	\centering
	\includegraphics[width=\SIpanelwidth]{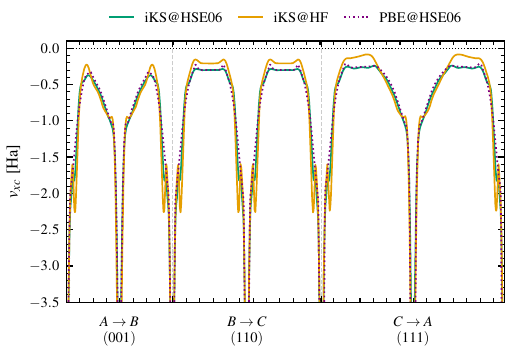}
	\caption{All-electron xc potentials of MgO from iKS@HSE06 and iKS@HF, compared with PBE evaluated on the HSE06 density (PBE@HSE06), along the path in the right panel of Fig.~\ref{fig:ionic_ae_potentials}. Minor ticks on the horizontal axis mark 1~Bohr intervals along the path.}
	\label{fig:si_mgo_pbe_hse06}
\end{figure}
\clearpage

\subsubsection{Cu}
\begin{figure}[H]
	\centering
	\includegraphics[width=\textwidth]{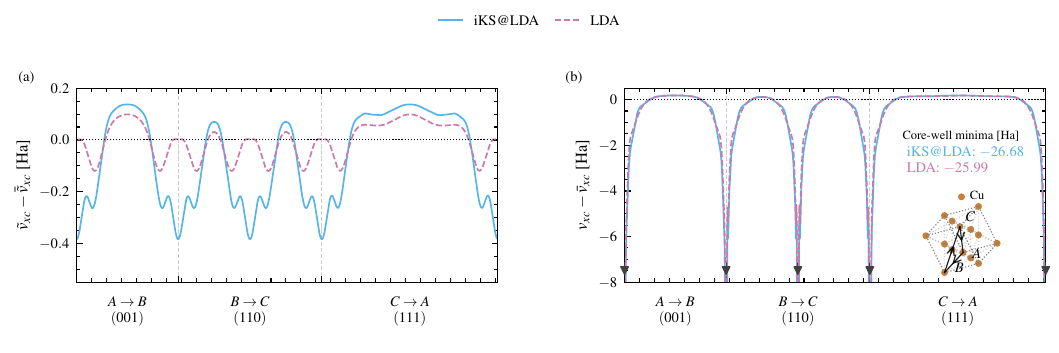}\par\medskip
	\setcounter{subfigure}{2}
	\SIplot{\SIpanelwidth}{2.351642in}{PS xc potential}{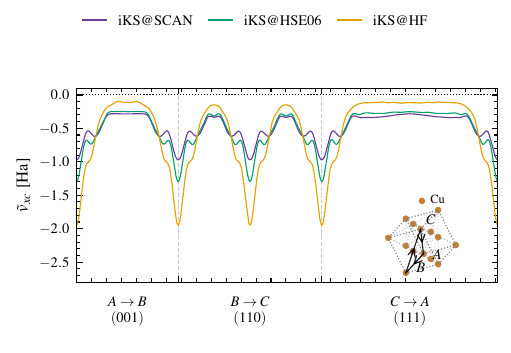}
	\hfill
	\SIplot{\SIpanelwidth}{2.351642in}{PS density}{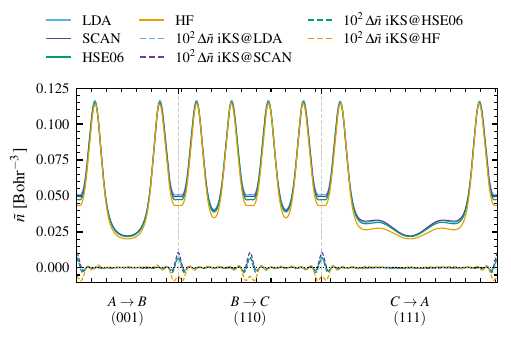}\par\medskip
	\SIplot[2.10in]{\SIpanelwidth}{3.15in}{Atomic density matrices}{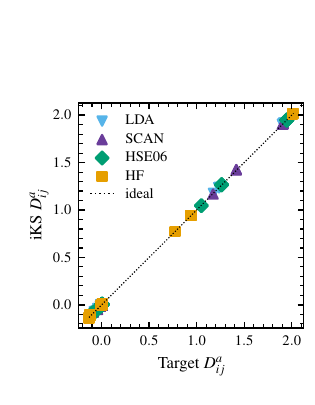}
	\hfill
	\SIplot{\SIpanelwidth}{3.15in}{Cu atomic xc potentials}{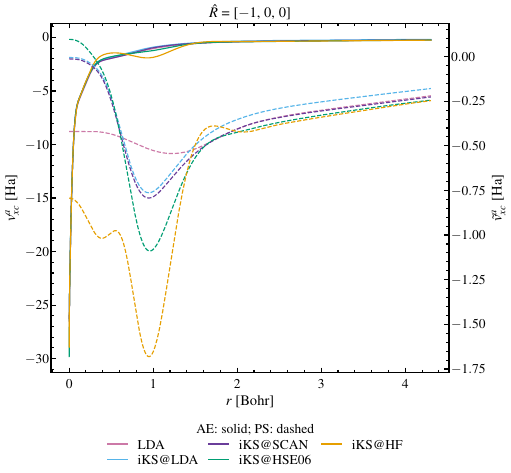}\par
	\caption{Cu: (a) PS and (b) AE xc potentials of iKS@LDA compared with the LDA potential, (c) PS xc potentials, (d) PS densities and residuals ($\times10^2$), (e) atomic density matrices, and (f) atomic xc potentials.}
	\label{fig:si_cu}
\end{figure}
\clearpage

\subsubsection{Fe}
\begin{figure}[H]
	\centering
	\includegraphics[width=\textwidth]{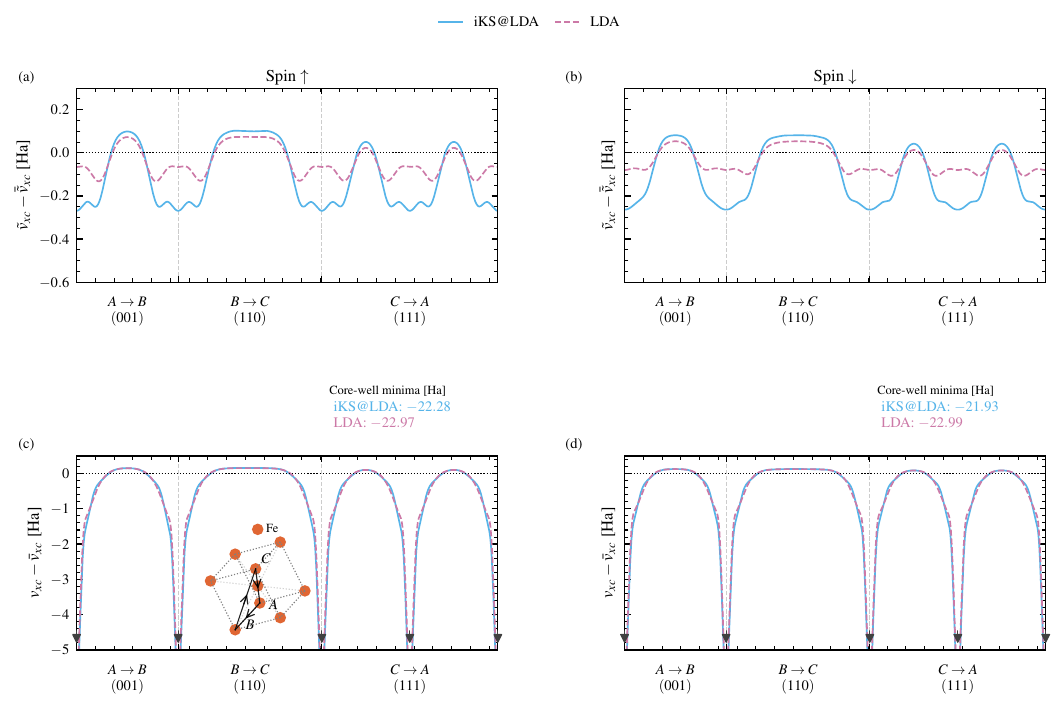}
	\setcounter{subfigure}{4}
	\\
	\subfloat[Atomic xc potentials, spin up (left) and spin down (right)]{\includegraphics[width=\textwidth]{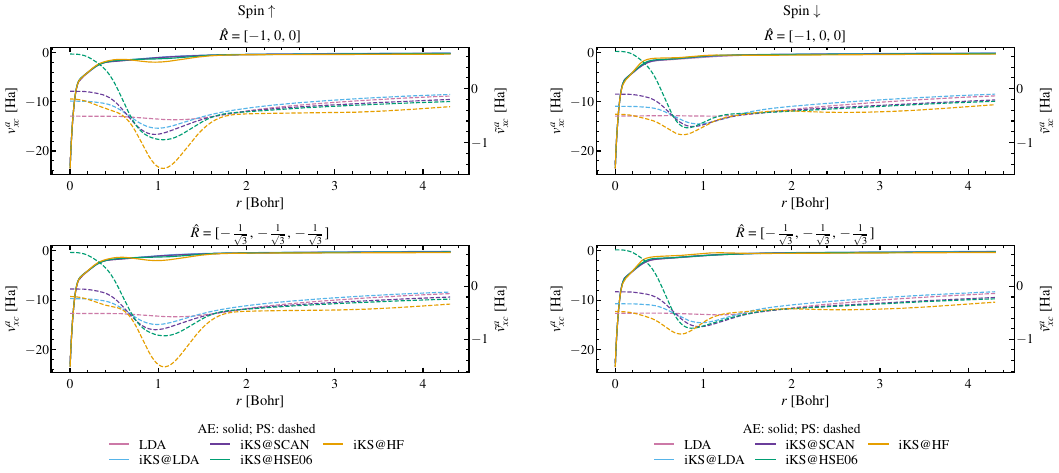}}
	\caption{Fe: (a,\,b) PS and (c,\,d) AE xc potentials of iKS@LDA compared with the LDA potential for the spin-up (left) and spin-down (right) channels, and (e) spin-resolved atomic xc potentials.}
	\label{fig:si_fe_lda}
\end{figure}
\clearpage

\begin{figure}[H]
	\centering
	\SIplot{\textwidth}{2.351642in}{PS xc potential}{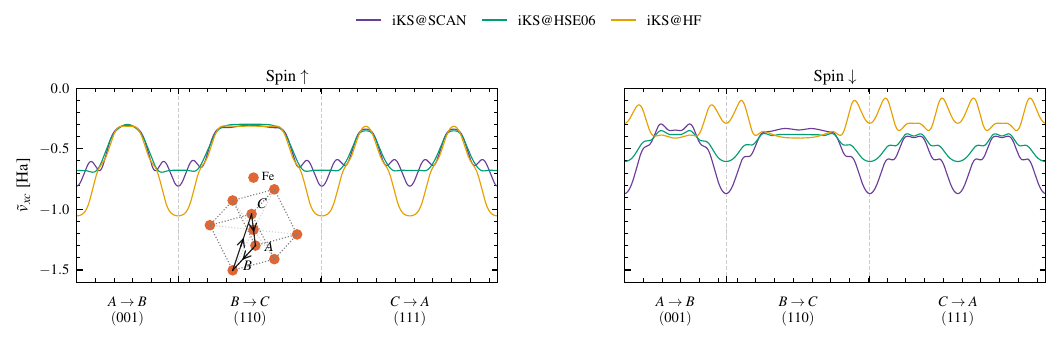}\par\medskip
	\SIplot{\textwidth}{2.351642in}{PS density}{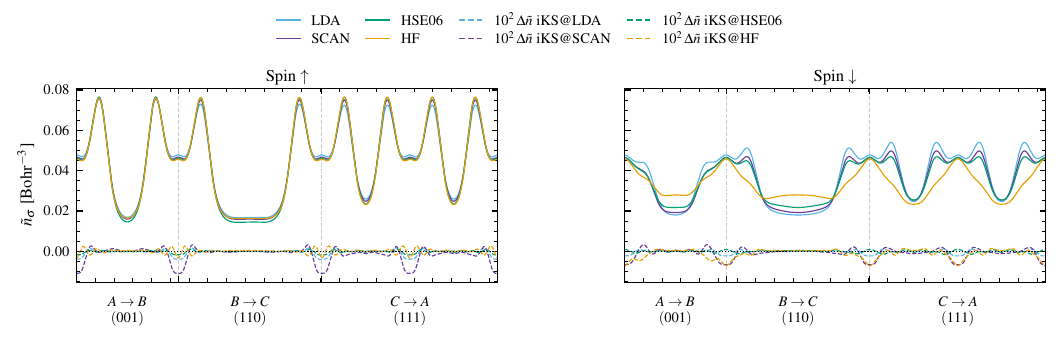}\par\medskip
	\SIplot{\textwidth}{2.70in}{Atomic density matrices}{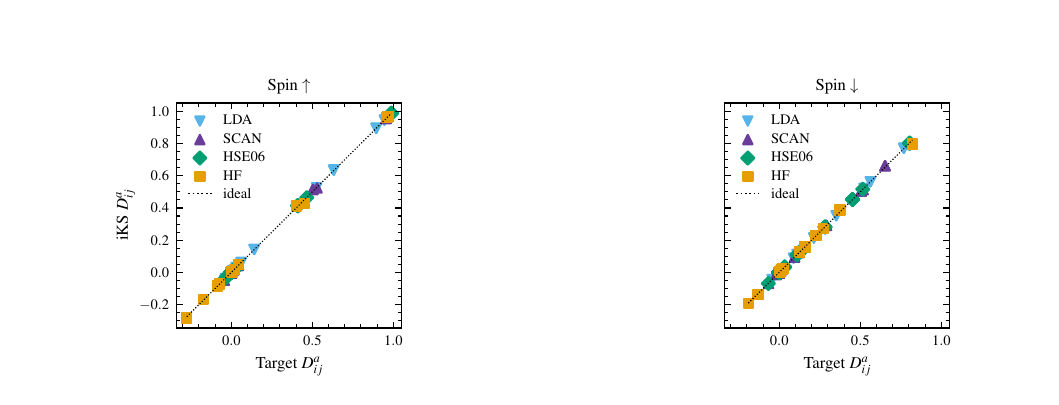}\par
	\caption{Fe: (a) PS xc potentials, (b) PS densities and residuals ($\times10^2$), and (c) atomic density matrices. Spin-up and spin-down channels are shown on the left and right, respectively.}
	\label{fig:si_fe}
\end{figure}
\clearpage

\subsubsection{Band structures of the metals}
\begin{figure}[H]
	\centering
	\begin{minipage}[t]{\SIpanelwidth}
		\centering
		\textbf{Cu}\\[2pt]
		\includegraphics[width=\textwidth]{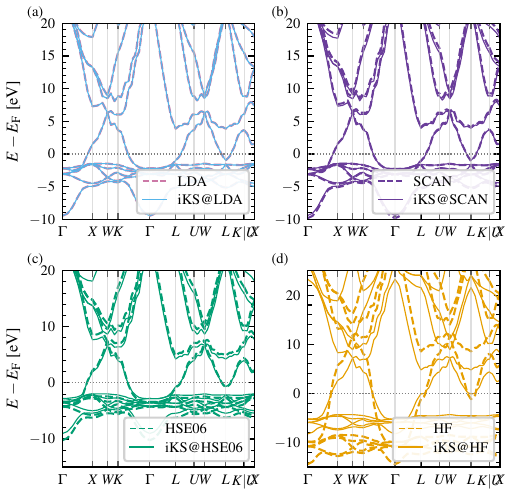}
	\end{minipage}
	\par\medskip
	\begin{minipage}[t]{\textwidth}
		\centering
		\textbf{Fe}\\[2pt]
		\includegraphics[width=\textwidth]{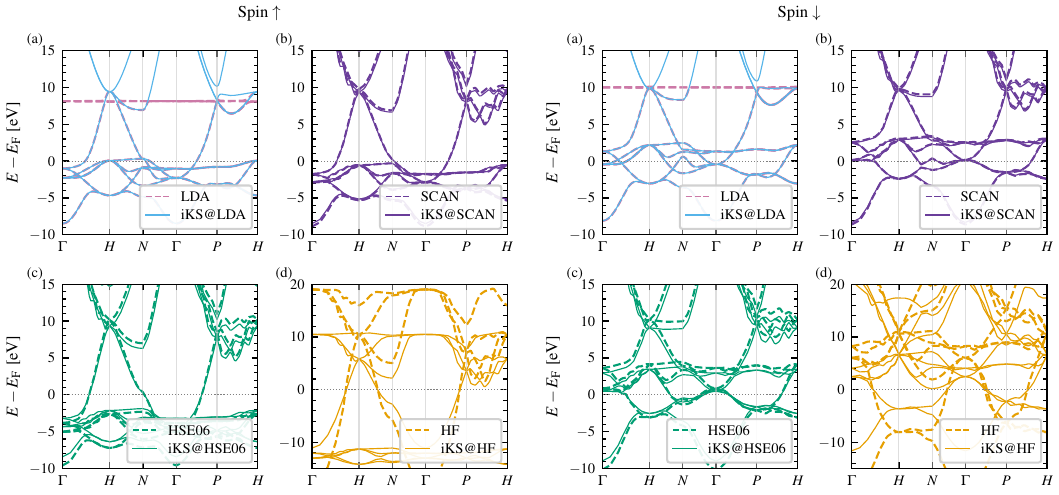}
	\end{minipage}
	\caption{Band structures of Cu (top) and of Fe for the spin-up (bottom left) and spin-down (bottom right) channels from the target calculations (dashed) and the corresponding iKS potentials (solid) for the (a) LDA, (b) SCAN, (c) HSE06, and (d) HF target densities. Energies are relative to the Fermi level.}
	\label{fig:si_metal_bandstructures}
\end{figure}

\begin{figure}[H]
	\centering
	\includegraphics[width=0.85\textwidth]{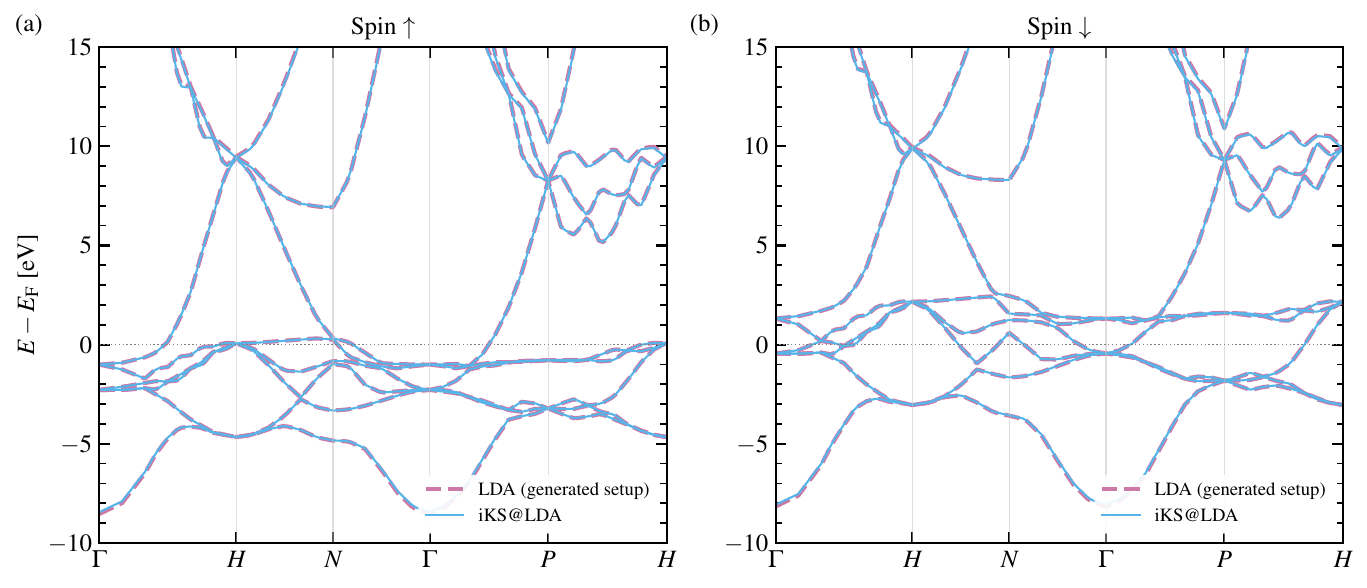}
	\caption{Fe bands for (a) spin up and (b) spin down from LDA with a newly generated Fe setup (dashed) and from iKS@LDA (solid), both interpolated from the $12\times12\times12$ mesh. The ghost level of the default setup is absent.}
	\label{fig:si_fe_gen2}
\end{figure}

The default Fe LDA setup (\texttt{gpaw-data} 1.2.1) produces a nearly flat band at $8.1$~eV (spin up) and $10.0$~eV (spin down) above the Fermi level, with a width of at most $0.14$~eV, absent from iKS@LDA (Fig.~\ref{fig:si_metal_bandstructures}).
Regenerating the setup with GPAW 25.7.1b1, retaining the $4s$, $4p$, and $3d$ valence states with an additional projector per channel and a $2.2$~Bohr cutoff radius, removes this level.
The remaining bands below $+6$~eV agree within $0.06$~eV, and the magnetic moments are nearly unchanged ($2.151$ and $2.149$~$\mu_\mathrm{B}$).
We therefore identify the flat level as a ghost state of the default setup.
Despite using the default-setup target density, iKS@LDA reproduces the bands of the regenerated setup (Fig.~\ref{fig:si_fe_gen2}).

\subsection{Molecular systems}

\subsubsection{\texorpdfstring{C$_3$H$_8$}{C3H8}}

\begin{figure}[H]
	\centering
	\includegraphics[width=\SIpanelwidth]{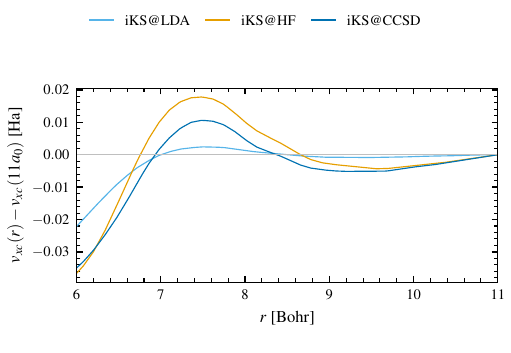}
	\caption{Asymptotic barriers in the xc potentials of C$_3$H$_8$ along the normal to the C--C--C plane, with $r$ measured from the central carbon. Each curve is shifted by its value at $r=11$~Bohr. LDA is included for comparison.}
	\label{fig:si_propane_barrier}
\end{figure}
\begin{figure}[H]
	\centering
	\SIplot{.80in}{2.70in}{Path}{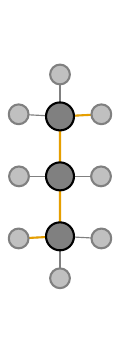}
	\hfill
	\SIplot{\SIpanelwidth}{2.70in}{AE xc potential, LDA}{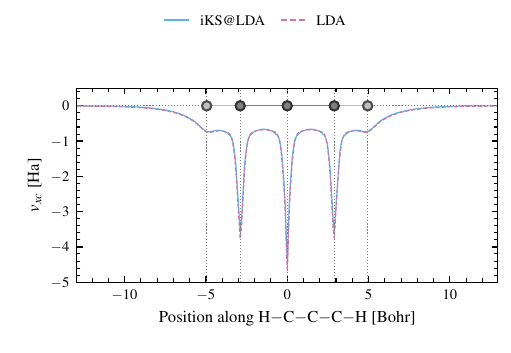}
	\hfill
	\SIplot{2.10in}{2.70in}{Atomic density matrices}{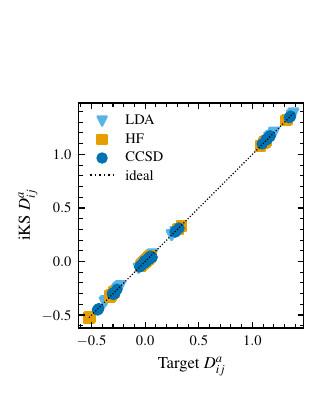}\par\medskip
	\SIplot{\SIpanelwidth}{2.351642in}{PS xc potential}{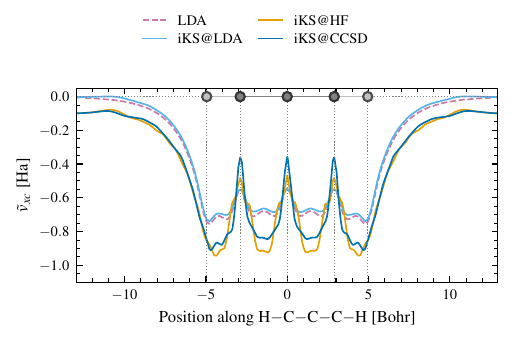}
	\hfill
	\SIplot{\SIpanelwidth}{2.351642in}{PS density}{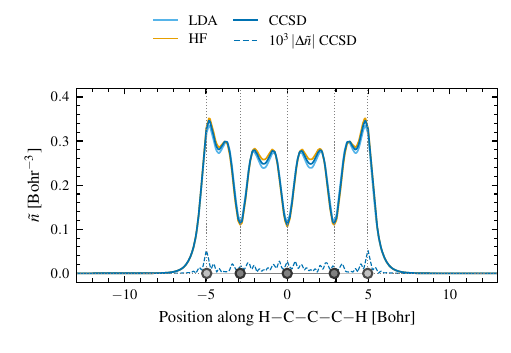}\par\medskip
	\SIplot{5.105853in}{3.15in}{Atomic xc potentials}{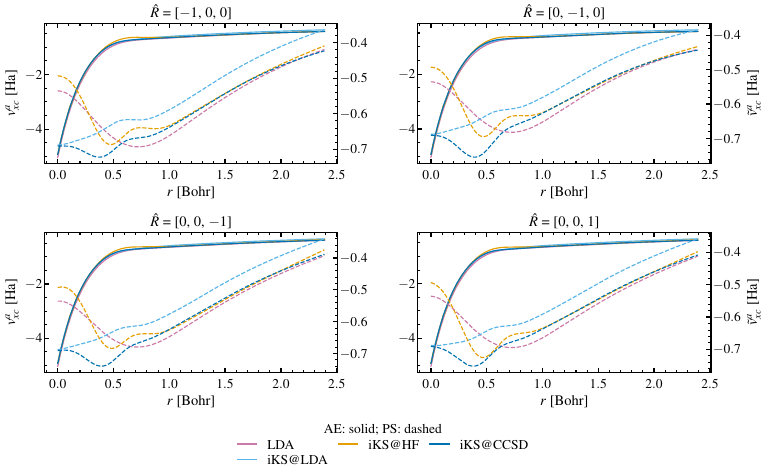}\par
	\caption{C$_3$H$_8$: (a) path used for the line plots, (b) AE xc potential of iKS@LDA compared with the LDA potential, (c) atomic density matrices, (d) PS xc potentials, (e) PS densities, and (f) atomic xc potentials.}
	\label{fig:si_propane}
\end{figure}
\clearpage

\subsubsection{\texorpdfstring{O$_2$}{O2}}
\begin{figure}[H]
	\centering
	\SIplot{\textwidth}{2.351642in}{AE xc potential, LDA}{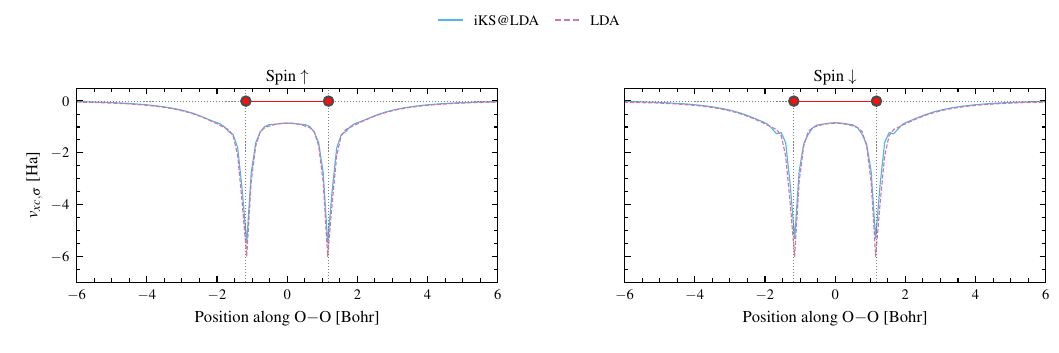}\par\medskip
	\SIplot{\textwidth}{2.351642in}{PS xc potential}{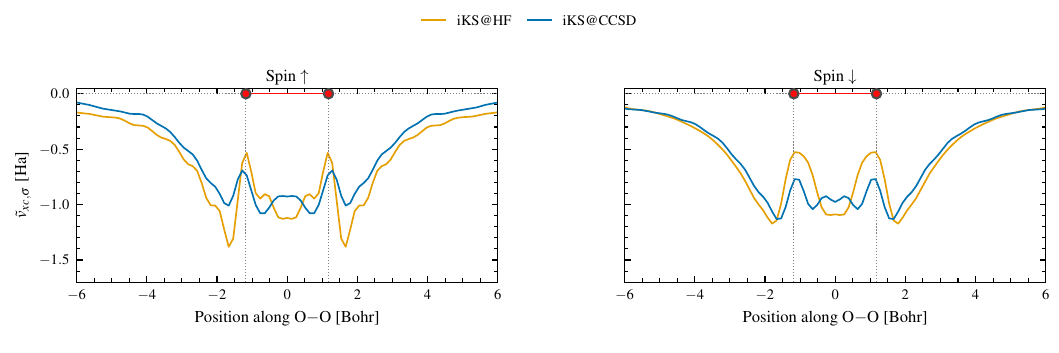}\par\medskip
	\SIplot{\textwidth}{2.351642in}{PS density}{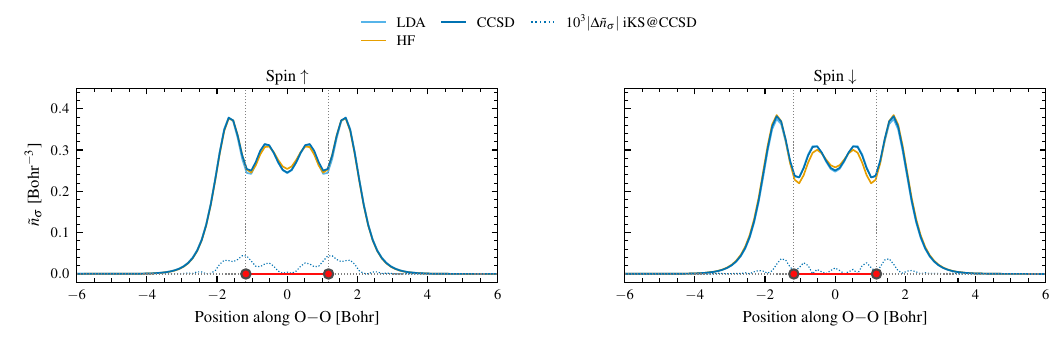}\par
	\caption{O$_2$: (a) AE xc potential of iKS@LDA compared with the LDA potential, (b) PS xc potentials, and (c) PS densities. Spin-up and spin-down channels are shown on the left and right, respectively. Atomic density matrices are shown in the continuation.}
	\label{fig:si_o2}
\end{figure}
\clearpage
\begin{figure}[H]
	\ContinuedFloat
	\renewcommand{\theHfigure}{si.cont.\arabic{figure}}
	\centering
	\setcounter{subfigure}{3}
	\SIplot{\textwidth}{2.70in}{Atomic density matrices}{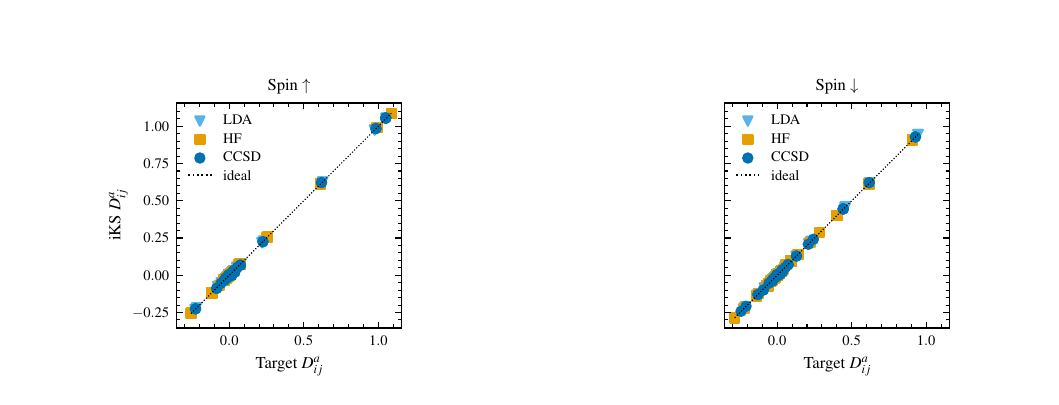}\par
	\caption{\textit{Continued.} O$_2$: (d) atomic density matrices.}
\end{figure}

\begin{figure}[H]
	\centering
	\includegraphics[width=\textwidth]{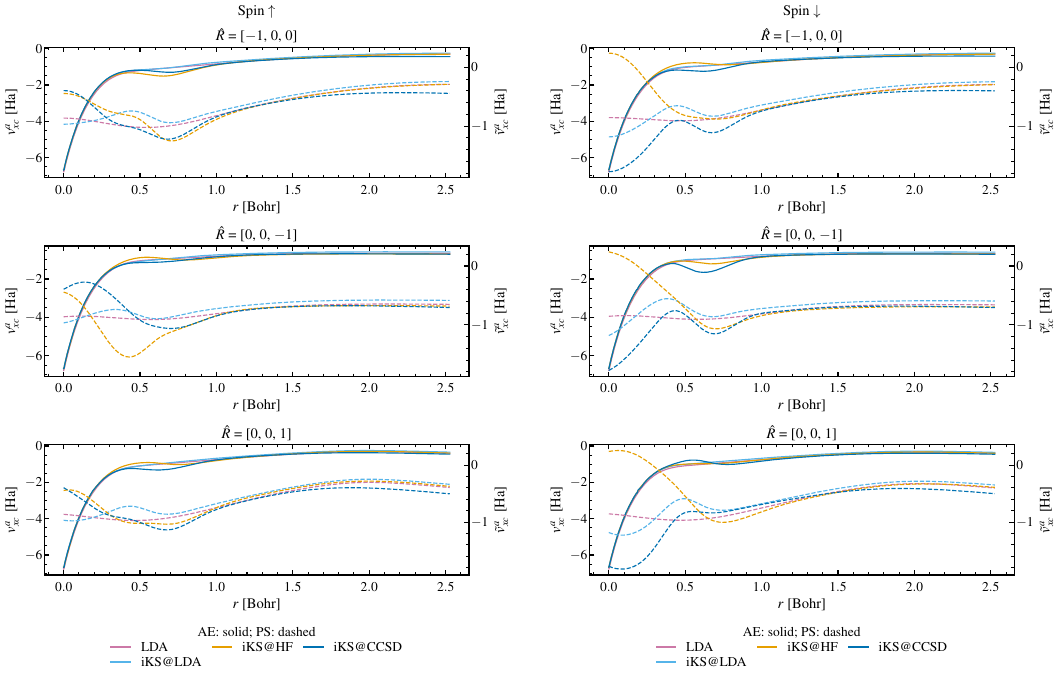}
	\caption{O$_2$: atomic xc potentials for the spin-up (left) and spin-down (right) channels.}
	\label{fig:si_o2_atomic}
\end{figure}
\clearpage

\subsubsection{\texorpdfstring{Sensitivity of the O$_2$ core wells}{Sensitivity of the O2 core wells}}
Starting from the iKS@CCSD potential, we add $A\,b(r;R)$ to the one-center AE potential of both O atoms, one spin channel at a time, with $A=\pm5$~Ha and
$b(r;R)=\exp[1-1/(1-r^2/R^2)]$ for $r<R$ and zero otherwise.
For each perturbation, we solve the KS equations at the fixed target electrostatic potential and evaluate the unregularized objective $J$ and the coarse-grid PS density error $\tilde{\mathcal{E}}_1$.

\begin{figure}[H]
	\centering
	\includegraphics[width=0.85\textwidth]{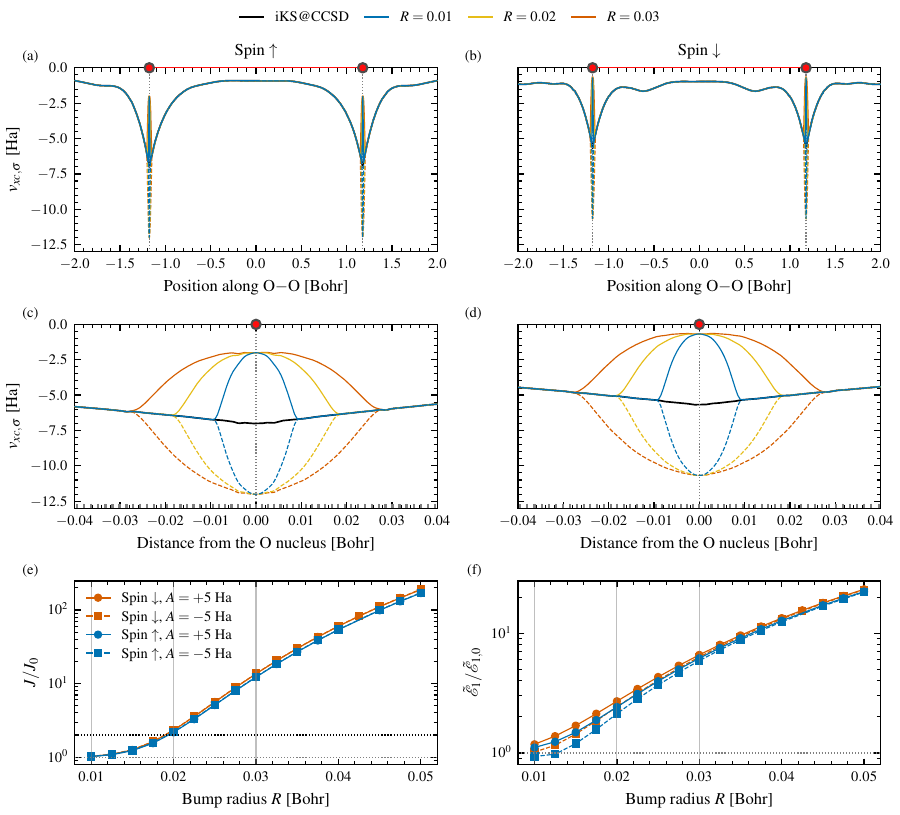}
	\caption{O$_2$, CCSD target: localized perturbations of the one-center AE potential by $\pm5$~Ha (solid: $+$, dashed: $-$) with support radii $R=0.01$, $0.02$, and $0.03$~Bohr. (a,b)~AE potential along the bond. (c,d)~Zoom at one nucleus (gray ticks: radial grid points). (e,f)~$J/J_0$ and $\tilde{\mathcal{E}}_1/\tilde{\mathcal{E}}_{1,0}$ as functions of $R$ (Table~\ref{tab:si_core_bumps}).}
	\label{fig:si_core_bumps}
\end{figure}

\begin{table}[H]
	\caption{O$_2$, CCSD target: $J/J_0$ and $\tilde{\mathcal{E}}_1/\tilde{\mathcal{E}}_{1,0}$ after adding a bump of support radius $R$ (Bohr) with $N_R$ radial grid points to the one-center AE potential. Entries are $+5$~Ha~/~$-5$~Ha. At the converged iKS potential $J_0=8.74\times10^{-8}$ and $\tilde{\mathcal{E}}_{1,0}=3.2\times10^{-5}$.}
	\label{tab:si_core_bumps}
	\centering
	\begin{ruledtabular}
		\begin{tabular}{rr*{4}{c}}
			      &       & \multicolumn{2}{c}{$J/J_0$} & \multicolumn{2}{c}{$\tilde{\mathcal{E}}_1/\tilde{\mathcal{E}}_{1,0}$}                              \\
			\cline{3-4}\cline{5-6}
			$R$   & $N_R$ & $\uparrow$                  & $\downarrow$                                                          & $\uparrow$  & $\downarrow$ \\
			\colrule
			0.010 & 8     & 1.02 / 1.02                 & 1.02 / 1.03                                                           & 1.11 / 0.93 & 1.18 / 1.02  \\
			0.015 & 11    & 1.23 / 1.24                 & 1.25 / 1.26                                                           & 1.49 / 1.20 & 1.69 / 1.44  \\
			0.020 & 15    & 2.17 / 2.20                 & 2.32 / 2.34                                                           & 2.42 / 2.13 & 2.71 / 2.43  \\
			0.025 & 18    & 5.11 / 5.16                 & 5.61 / 5.65                                                           & 3.98 / 3.70 & 4.32 / 4.05  \\
			0.030 & 21    & 12.3 / 12.3                 & 13.6 / 13.7                                                           & 6.19 / 5.91 & 6.61 / 6.35  \\
			0.035 & 25    & 27.0 / 27.2                 & 30.0 / 30.2                                                           & 9.11 / 8.83 & 9.63 / 9.38  \\
			0.040 & 28    & 54.0 / 54.3                 & 60.2 / 60.5                                                           & 12.8 / 12.5 & 13.4 / 13.2  \\
			0.045 & 31    & 99.2 / 100.0                & 111 / 111                                                             & 17.2 / 16.9 & 18.0 / 17.8  \\
			0.050 & 34    & 170 / 172                   & 190 / 191                                                             & 22.4 / 22.1 & 23.4 / 23.2  \\
		\end{tabular}
	\end{ruledtabular}
\end{table}